\documentclass[fleqn,10pt]{wlscirep}
\usepackage[utf8]{inputenc}
\usepackage[T1]{fontenc}
\usepackage{bm}
\usepackage{cite}
\usepackage{float}
\usepackage{setspace}
\usepackage{microtype}
\usepackage{booktabs}
\usepackage{array}
\usepackage{caption}
\usepackage{hyperref}

\usepackage{longtable,algorithm,algorithmic,tabularx,multirow,placeins,needspace}
\hypersetup{pdfauthor={Rui Zhang, Qinyuan Zheng, Xian-Zhe Tao, Yibo Chen,
    Xiaowei Huang, Jiawei Zhang, Man-Hong Yung, Jun-Han Huang}}
\title{Phase-leading simulated bifurcation for combinatorial optimization}
\author[1,2,5]{Rui~Zhang}
\author[1,2]{Qinyuan~Zheng}
\author[3,4]{Xian-Zhe~Tao}
\author[2,5]{Yibo~Chen}
\author[2,5]{Xiaowei~Huang}
\author[1,2,5]{Jiawei~Zhang}
\author[3,4,*]{Man-Hong~Yung}
\author[2,5,*]{Jun-Han~Huang}
\affil[1]{School of Artificial Intelligence, University of Chinese Academy of Sciences, Beijing 100049, China}
\affil[2]{State Key Laboratory of Genome and Multi-omics Technologies, BGI Research, Shenzhen 518083, China}
\affil[3]{International Quantum Academy, Shenzhen 518048, China}
\affil[4]{Shenzhen Institute for Quantum Science and Engineering, Southern University of Science and Technology, Shenzhen 518055, China}
\affil[5]{Quantum Bioinformatics Joint Laboratory, Hangzhou 310051, China}
\affil[*]{Corresponding authors (emails: \href{mailto:yung@iqasz.cn}{yung@iqasz.cn}, \href{mailto:huangjunhan@genomics.cn}{huangjunhan@genomics.cn})}
\begin{abstract}
Simulated bifurcation (SB) uses quantum-inspired oscillator
dynamics to solve combinatorial optimization problems, but its
trajectories may settle into suboptimal spin configurations.
We propose phase-leading simulated bifurcation (PLSB), which
extrapolates oscillator positions using their current momenta before
evaluating the coupling field. With a positive lead time, this
extrapolation advances the phase of local harmonic components.
The ballistic variant (PLbSB) uses
predicted positions, introducing mode-dependent velocity feedback
when the predictor bounds are inactive. The discrete variant (PLdSB)
uses predicted signs, allowing an oscillator's contribution to
neighboring fields to reverse while its actual position retains its
sign. Both variants retain one coupling-matrix product per iteration.
Across 31 benchmark instances from Gset, K2000 and the Beasley collection
of quadratic unconstrained binary optimization problems, ablations show that phase-leading coupling reduces
the mean relative gap to the best-known objective values in both
solver families. PLbSB reaches the best-known value at least once on
22 instances, compared with 0 for ballistic SB (bSB) and 9 for
tabu-enhanced bSB. On a system with an NVIDIA T4 GPU,
PLdSB has a lower estimated time to solution (TTS) than discrete SB (dSB)
on 30 instances. These estimates include parameter preparation time,
with a median dSB-to-PLdSB TTS ratio of 1.87. For haplotype phasing
on chromosome~22 of the benchmark human genome HG002, replacing bSB
coupling with PLbSB coupling
in the original iterative single-nucleotide polymorphism (SNP)-based QHap-fast workflow reduces the
Hamming error rate from 24.60\% to 7.25\%. The single-pass workflow
combines one PLbSB solve per connected component with genomic-prefix
refinement, yielding Hamming and switch error rates of zero
in QHap's blockwise evaluation of 28,656 SNPs. These results suggest that
incorporating oscillator momentum into the coupling field may favor
lower-energy spin configurations.
\end{abstract}
\begin{document}
\raggedbottom
\maketitle
\thispagestyle{empty}
\noindent{\sffamily\small\textbf{Keywords}\quad simulated bifurcation, phase-leading coupling, quantum-inspired optimization,
combinatorial optimization, Ising model, haplotype phasing\par}

\section{Introduction}

Many combinatorial optimization problems require high-quality discrete
solutions within a limited computational budget. In weighted Max-Cut,
for example, each vertex is assigned to one of two sets to maximize
the total weight of the edges between them. Relaxation methods and
local search approach such problems through continuous approximations
and discrete moves, respectively~\cite{Goemans1995,Burer2002,Trevisan2009Spectral,Benlic2013,Palubeckis2006}.
Max-Cut and other quadratic unconstrained binary optimization (QUBO)
problems can be expressed as the minimization of an energy over
interacting Ising spins~\cite{Lucas2014,Barahona1982}. Simulated
annealing, quantum annealing, and dynamical Ising solvers all seek
low-energy configurations of these spins~\cite{Kirkpatrick1983,Kadowaki1998,HopfieldTank1985,Mohseni2022}.
Optical Ising machines implement spin interactions through coupled
oscillators or spatial light modulation~\cite{Marandi2014,McMahon2016,Ye2023}.
Numerical approaches evolve continuous states or optimize product-state
energies and variational free energies~\cite{Tiunov2019,Bowles2022,Shen2025}.
For oscillator-based solvers, the question is how the continuous
dynamics select a low-energy spin configuration at readout~\cite{Bohm2021Nonlinearity,Wang2023Bifurcation,Lamers2024Continuation}.

Simulated bifurcation (SB) evolves coupled classical oscillators and
draws its inspiration from adiabatic quantum computation with nonlinear
oscillators~\cite{Goto2016,Goto2019}. Its ballistic and discrete
variants (bSB and dSB) confine oscillator positions with perfectly
inelastic walls. To evaluate the coupling field, bSB uses the
continuous positions and dSB uses their signs~\cite{Goto2021}. Both
variants combine one coupling-matrix product per iteration with
elementwise updates, a structure well suited to parallel
computation~\cite{Tatsumura2019FPGA,Tatsumura2021Scaleout}. Their
relative performance varies across problem instances~\cite{Zeng2024}.

Several extensions of dynamical Ising solvers modify the evolution of
their continuous states. For example, gain regulation and amplitude
correction alter the growth and saturation of oscillator
amplitudes~\cite{Kalinin2018,Leleu2019,Leleu2021,Reifenstein2021}.
Heated SB modifies the momentum dynamics~\cite{Kanao2022}. Other
approaches steer trajectories through nonlinear control of individual
bifurcation parameters or history-dependent feedback~\cite{Goto2026,Xu2026NonMarkov}.
Tabu-enhanced SB (TESB) derives penalties from configurations sampled
during a warm-up stage, drawing on the use of search memory in tabu
optimization~\cite{Tao2026,Glover1998,Glover2021}. SB variants can
also share information across trajectories or use statistics of the
trajectory population~\cite{Xiao2026,Liu2026AEQSB}.

In bSB and dSB, reversing the momenta while holding the positions
fixed leaves the coupling field unchanged. Between wall impacts,
momentum equals velocity in the normalized equations for both
variants, so the current position and momentum yield a first-order
prediction of the position a short time ahead. Related extrapolation
and inertial methods have long been studied in continuous
optimization~\cite{Polyak1964,Su2016,Muehlebach2019Dynamics}.
Momentum-dependent updates have also been explored in analog Ising
algorithms~\cite{Brown2024Momentum,VanVooren2026Adam}. PulseCIM
combines lookahead coupling with preconditioning and smooth saturation
in a simulated coherent Ising machine~\cite{Salloum2026PulseCIM}.
Here, we examine lookahead coupling within the second-order
oscillator dynamics of SB, focusing on the distinct responses
of ballistic and discrete interactions.
Evaluating the bSB coupling at predicted positions can change the
field even if every coordinate retains its sign. With the dSB
coupling, the field can change only if at least one predicted sign
differs from the corresponding current sign. How do these different
responses affect the final spin configurations?

We introduce phase-leading simulated bifurcation (PLSB), which extrapolates
each oscillator's position along its current momentum. For a local harmonic
component, phase is the angle that describes progress through an oscillation
cycle. With a positive lead time, linear extrapolation advances this phase,
causing the extrapolated component to reach its peaks earlier than the
original component. This phase advance motivates the term \emph{phase
leading}. PLSB bounds the predicted position to the oscillator interval
before evaluating the coupling field.
When the predictor bounds are inactive, the ballistic variant (PLbSB)
introduces a velocity-dependent term into the coupling force. In each
eigenmode of the coupling matrix, the coefficient of the modal velocity is
proportional to the corresponding eigenvalue. The discrete variant (PLdSB) uses predicted signs, so an oscillator's
contribution to its neighbors' fields can reverse while its actual sign is
unchanged. Both phase-leading
variants retain the restoring force, inelastic wall condition, and
binary readout shared by bSB and dSB. Each requires one multiplication
by the coupling matrix per iteration.

When the oscillator momenta vanish, the predicted and actual positions
coincide. To test whether prediction during motion improves the final
spin configurations, we compare each variant with its zero-lead
control on Max-Cut instances and QUBO instances from the Beasley
collection. With initial states, coupling scales, and integration
steps matched, enabling prediction reduces the mean relative gap to
the best-known objective values in both families. We also compare bSB and dSB with their respective tabu-enhanced and
phase-leading variants in terms of time to solution, accounting for
parameter preparation in each batch runtime.

Beyond the benchmark instances, we examine the use of PLSB for weighted
Max-Cut problems arising in haplotype phasing. Haplotype phasing infers
which alleles at different heterozygous sites lie on the same chromosome
copy in a diploid genome. The term phase has a different meaning here from
that in phase-leading coupling: genetic phase describes the relative
assignment of alleles to homologous chromosomes, whereas oscillation phase
describes progress through an oscillation cycle. The single-nucleotide
polymorphism (SNP)-based QHap-fast workflow represents the phasing problem
as a weighted graph constructed from sequencing reads, which are base
sequences obtained from DNA fragments. Each vertex represents a heterozygous
SNP, and each edge represents read-based evidence linking two sites. The
edge weight measures how strongly this evidence supports one relative phase
over the other. QHap-fast uses bSB to solve weighted Max-Cut problems on
this graph and determine where to swap the initial allele assignments
between the two haplotypes~\cite{Zhang2026QHap}. We evaluate this
application on chromosome~22 of HG002, a human genome widely used for
benchmarking genomic analyses~\cite{Zook2016GIAB}. In the original iterative
QHap-fast workflow, replacing only the coupling rule of bSB with that of
PLbSB improves phasing accuracy. In the single-pass workflow, we replace
repeated graph partitioning with one production solve per connected
component and apply the same genomic-prefix refinement to the partitions
returned by bSB and PLbSB. After prefix refinement, the haplotypes obtained
with PLbSB have Hamming and switch error rates of zero in QHap's blockwise
evaluation. These comparisons link the choice of coupling field to the
quality of the final Ising solutions and, in the original iterative
workflow, to phasing accuracy.

\section{Ising formulation and simulated bifurcation}

For a system of $N$ spins, we seek a configuration
$\boldsymbol{s}\in\{-1,+1\}^{N}$ that minimizes the Ising energy
\begin{equation}
 E(\boldsymbol{s})=-\tfrac12\boldsymbol{s}^{\mathsf T}J\boldsymbol{s}
 -\boldsymbol{h}^{\mathsf T}\boldsymbol{s},
 \label{eq:ising}
\end{equation}
where $J=J^{\mathsf T}\in\mathbb{R}^{N\times N}$ is the coupling
matrix and $\boldsymbol{h}\in\mathbb{R}^{N}$ is the vector of static
local fields. Since $s_i^2=1$, the diagonal terms contribute the
constant $-\tfrac12\sum_i J_{ii}$ to the energy. We therefore set
$J_{ii}=0$.

Ising energy minimization and QUBO are equivalent under a change of
binary variables, up to an additive constant in the objective.
For weighted Max-Cut on a graph with symmetric, zero-diagonal weight
matrix $W$, the spin signs specify the two sides of the cut. Setting
$J=-W$ and $\boldsymbol{h}=\boldsymbol{0}$ gives the cut weight
\begin{equation}
 \begin{aligned}
 C(\boldsymbol{s})
  &=\frac14\left(\boldsymbol{1}^{\mathsf T}W\boldsymbol{1}
       -\boldsymbol{s}^{\mathsf T}W\boldsymbol{s}\right)\\
  &=-\frac12 E(\boldsymbol{s})
       -\frac14\boldsymbol{1}^{\mathsf T}J\boldsymbol{1},
 \end{aligned}
 \label{eq:maxcut}
\end{equation}
where $\boldsymbol{1}$ is the $N$-dimensional all-ones vector.

For a general QUBO, let $Q\in\mathbb{R}^{N\times N}$ be a symmetric
coefficient matrix and consider minimizing
$F_Q(\boldsymbol{z})=\boldsymbol{z}^{\mathsf T}Q\boldsymbol{z}$
over $\boldsymbol{z}\in\{0,1\}^N$. Write
$\boldsymbol{z}=(\boldsymbol{1}-\boldsymbol{s})/2$. Choosing $J_{ij}=-Q_{ij}/2$
for $i\ne j$ and $\boldsymbol{h}=Q\boldsymbol{1}/2$ gives
\begin{equation}
 F_Q(\boldsymbol{z})=E(\boldsymbol{s})+\tfrac14
 \bigl(\boldsymbol{1}^{\mathsf T}Q\boldsymbol{1}+\operatorname{tr}Q\bigr).
 \label{eq:qubo}
\end{equation}
Here $\operatorname{tr}Q$ is the sum of the diagonal entries of $Q$.
We report the cut weight $C$ for Max-Cut and the objective value $F_Q$ for
QUBO. For the Beasley instances, the input coefficients are the negatives
of the original maximization coefficients.

For one trajectory of bSB or dSB, let $\boldsymbol{x}_k,\boldsymbol{y}_k
\in\mathbb{R}^{N}$ denote the oscillator position and momentum vectors
before iteration $k$, and let $\boldsymbol{u}_k$ denote the input
vector to $J$. We set $a_0=1$ in the bSB and dSB equations of motion,
so that $\dot{\boldsymbol{x}}=\boldsymbol{y}$ between wall impacts.
The pump increases linearly as $p_k=k/(K-1)$ for $k=0,\ldots,K-1$,
where $K>1$ is the number of iterations. In each semi-implicit Euler
step, we first update the momenta using the force at the current
positions and then advance the positions with the updated
momenta~\cite{Goto2021}. An asterisk marks a value before the
inelastic wall is applied. With coupling scale $\xi>0$ and step
size $\Delta t>0$, the tentative updates are
\begin{align}
 \boldsymbol{y}_k^* &=
 \boldsymbol{y}_k+\Delta t
 \bigl[-(1-p_k)\boldsymbol{x}_k+\xi(J\boldsymbol{u}_k+\boldsymbol{h})\bigr],
 \label{eq:sb-momentum}\\
 \boldsymbol{x}_k^* &=
 \boldsymbol{x}_k+\Delta t\,\boldsymbol{y}_k^*.
 \label{eq:sb-position}
\end{align}
In Eq.~\eqref{eq:sb-momentum}, the coupling input is
\begin{equation}
 \boldsymbol{u}_k =
 \begin{cases}
  \boldsymbol{x}_k, & \text{for bSB},\\
  \operatorname{sgn}(\boldsymbol{x}_k), & \text{for dSB}.
 \end{cases}
 \label{eq:sb-coupling-input}
\end{equation}
The elementwise sign has $\operatorname{sgn}(0)=0$ in the coupling.
Within a fixed sign pattern, the dSB interaction field is constant
and the bSB field can vary with the oscillator positions.

If the tentative position of oscillator $i$ lies outside $[-1,1]$,
the inelastic wall returns it to the boundary and sets its momentum
to zero. The state at the next iteration is
\begin{equation}
 (x_{k+1,i},y_{k+1,i})=
 \begin{cases}
  (\operatorname{sgn}(x_{k,i}^*),0), & |x_{k,i}^*|>1,\\
  (x_{k,i}^*,y_{k,i}^*), & |x_{k,i}^*|\leq1.
 \end{cases}
 \label{eq:sb-wall}
\end{equation}
The final readout is $s_i=+1$ for $x_{K,i}\geq 0$ and $s_i=-1$
otherwise. In both variants, the vector $\boldsymbol{u}_k$ supplied
to $J$ depends only on the current positions. The phase-leading
variants introduced next use the oscillator momenta to predict the
positions at which the coupling is evaluated.

\section{Phase-leading simulated bifurcation}
\label{sec:plsb}

\subsection{Phase-leading coupling}
\label{sec:predictive_coupling}

Consider a smooth segment of an oscillator trajectory between wall
impacts. At continuous time $t$, a first-order Taylor expansion gives
$x(t+\tau)=x(t)+\tau\dot{x}(t)+O(\tau^2)$ for a short lead time
$\tau\geq0$. Since $\dot{x}=y$ in the normalized equations, PLSB
forms the prediction
$\widetilde{\boldsymbol{x}}_k=\boldsymbol{x}_k+\tau\boldsymbol{y}_k$
from the position and momentum at the start of iteration $k$.
We bound each predicted coordinate to $[-1,1]$ to obtain the vector
$\boldsymbol{q}_k$. Its component for oscillator $i$ is
\begin{equation}
 q_{k,i}=
 \begin{cases}
  \operatorname{sgn}(\widetilde{x}_{k,i}), & |\widetilde{x}_{k,i}|>1,\\
  \widetilde{x}_{k,i}, & |\widetilde{x}_{k,i}|\leq1.
 \end{cases}
 \label{eq:pl-coordinate}
\end{equation}
Substituting $\boldsymbol{q}_k$ for $\boldsymbol{x}_k$ in
Eq.~\eqref{eq:sb-coupling-input} gives the two phase-leading coupling
inputs
\begin{equation}
 \boldsymbol{u}_k=
 \begin{cases}
  \boldsymbol{q}_k, & \text{for PLbSB},\\
  \operatorname{sgn}(\boldsymbol{q}_k), & \text{for PLdSB}.
 \end{cases}
 \label{eq:pl-coupling-input}
\end{equation}
In Eq.~\eqref{eq:sb-momentum}, the prediction changes only the coupling
input $\boldsymbol{u}_k$, while the restoring force uses the actual
position $\boldsymbol{x}_k$. We then advance $\boldsymbol{x}_k$ with the
updated momentum according to Eq.~\eqref{eq:sb-position} and apply the
inelastic-wall rule in Eq.~\eqref{eq:sb-wall}. With identical
initial states and numerical parameters, setting $\tau=0$ recovers
the corresponding baseline update because
$\boldsymbol{q}_k=\boldsymbol{x}_k$.

For a local harmonic component $x(t)=x_{\mathrm{c}}+A\cos(\omega t)$,
let $x_{\mathrm{c}}$ denote its center, $A$ its amplitude, and
$\omega$ its angular frequency. Before bounding, the extrapolated
coordinate is
\begin{equation}
 x(t)+\tau y(t)=x_{\mathrm{c}}+A\sqrt{1+(\tau\omega)^2}\,
 \cos\!\left[\omega t+\arctan(\tau\omega)\right].
 \label{eq:harmonic-lead}
\end{equation}
Equation~\eqref{eq:harmonic-lead} quantifies the phase advance described in
Section~1. Before bounding, the linear extrapolation advances the phase of
the harmonic component by $\arctan(\tau\omega)$ and scales its amplitude by
$\sqrt{1+(\tau\omega)^2}$.

Algorithm~\ref{alg:plsb} evolves a batch of $B$ trajectories in
parallel. For $b=0,\ldots,B-1$, $\boldsymbol{x}_k^{(b)}$ and
$\boldsymbol{y}_k^{(b)}$ denote the position and momentum of trajectory
$b$ at iteration $k$. The batch shares a coupling scale $\xi$. Each
trajectory receives a lead time $\tau_b$ and an integration step
$\Delta t_b$ before evolution, as described in
Section~\ref{sec:plsb_parameters}. Both remain fixed along that
trajectory.

\begin{algorithm}[htbp]
 \caption{Phase-leading simulated bifurcation}
 \label{alg:plsb}
 \begin{algorithmic}[1]
  \REQUIRE $J$, $\boldsymbol{h}$, coupling variant (PLbSB or PLdSB),
           number of iterations $K$, batch size $B$
  \STATE Determine $\xi$ and assign $(\tau_b,\Delta t_b)$ to each trajectory.
  \STATE For every $b$, draw all coordinates of $\boldsymbol{x}_0^{(b)}$
         and $\boldsymbol{y}_0^{(b)}$ independently from $\mathcal U(-0.01,0.01)$.
  \FOR{$k=0,\ldots,K-1$}
   \STATE Set $p_k=k/(K-1)$.
   \FOR{$b=0,\ldots,B-1$ in parallel}
    \STATE Form $\widetilde{\boldsymbol{x}}_k^{(b)}
           =\boldsymbol{x}_k^{(b)}+\tau_b\boldsymbol{y}_k^{(b)}$
           and obtain $\boldsymbol{q}_k^{(b)}$ by Eq.~\eqref{eq:pl-coordinate}.
    \STATE Set $\boldsymbol{u}_k^{(b)}$ by Eq.~\eqref{eq:pl-coupling-input}
           for the chosen variant.
    \STATE Advance momentum and then position by Eqs.~\eqref{eq:sb-momentum}
           and~\eqref{eq:sb-position} with step $\Delta t_b$.
    \STATE Apply Eq.~\eqref{eq:sb-wall} to obtain
           $(\boldsymbol{x}_{k+1}^{(b)},\boldsymbol{y}_{k+1}^{(b)})$.
   \ENDFOR
  \ENDFOR
  \STATE Read out $\boldsymbol{s}^{(b)}$ from each $\boldsymbol{x}_K^{(b)}$
         and return a configuration with the lowest Ising energy among the $B$ readouts.
 \end{algorithmic}
\end{algorithm}

\subsection{Dynamical effects and Ising configurations}
\label{sec:plsb_dynamics}

Phase-leading coupling changes how each oscillator contributes to the
fields acting on its neighbors. In PLbSB this contribution varies
continuously with the predicted position. In PLdSB the predicted and current positions give
different contributions only when their signs differ.

Consider PLbSB between wall impacts, with fixed pump $p$ and inactive
predictor bounds. Substituting the ballistic input from
Eq.~\eqref{eq:pl-coupling-input} into the equations of motion gives
\[
 \dot{\boldsymbol{x}}=\boldsymbol{y},\qquad
 \dot{\boldsymbol{y}}=-(1-p)\boldsymbol{x}
 +\xi\bigl[J(\boldsymbol{x}+\tau\boldsymbol{y})+\boldsymbol{h}\bigr].
\]
To resolve the additional force $\xi\tau J\boldsymbol{y}$ into
independent modes, choose orthonormal eigenvectors of $J$ satisfying
$J\boldsymbol{v}_\ell=\lambda_\ell\boldsymbol{v}_\ell$ for
$\ell=1,\ldots,N$. The projections of position, momentum, and static
field onto $\boldsymbol{v}_\ell$ are
$z_\ell=\boldsymbol{v}_\ell^{\mathsf T}\boldsymbol{x}$,
$w_\ell=\boldsymbol{v}_\ell^{\mathsf T}\boldsymbol{y}=\dot z_\ell$,
and $h_\ell=\boldsymbol{v}_\ell^{\mathsf T}\boldsymbol{h}$,
respectively. Projecting the force onto the same eigenvector and
writing $a_\ell=1-p-\xi\lambda_\ell$ for the modal stiffness gives
\begin{equation}
 \ddot z_\ell-\xi\tau\lambda_\ell\dot z_\ell+a_\ell z_\ell=\xi h_\ell.
 \label{eq:plb-mode}
\end{equation}
For $\tau>0$, the feedback force $\xi\tau\lambda_\ell\dot z_\ell$
acts along the modal velocity when $\lambda_\ell>0$ and opposes it
when $\lambda_\ell<0$. The curvature of the quadratic coupling
energy $-\boldsymbol{x}^{\mathsf T}J\boldsymbol{x}/2$ along
$\boldsymbol{v}_\ell$ is $-\lambda_\ell$. The velocity feedback in each mode thus depends on its
directional curvature, a dependence also found in inertial optimization
methods with curvature-dependent damping~\cite{Alvarez2002Hessian,Muehlebach2019Dynamics}.

To examine one numerical step, consider the difference between
two nearby states evolving under the same fixed pump $p$ and static field
$\boldsymbol{h}$, with
neither predictor saturation nor a wall impact during the step.
The static field cancels in the difference. In the momentum update,
the coefficient of the previous momentum perturbation is
$d_\ell=1+\xi\tau\lambda_\ell\Delta t$, giving
$\delta w_{\ell,k+1}=d_\ell\delta w_{\ell,k}
-a_\ell\Delta t\,\delta z_{\ell,k}$. Advancing the position with
this updated momentum yields
\begin{equation}
 \begin{pmatrix}\delta z_{\ell,k+1}\\ \delta w_{\ell,k+1}\end{pmatrix}
 =M_\ell\begin{pmatrix}\delta z_{\ell,k}\\ \delta w_{\ell,k}\end{pmatrix},
 \qquad
 M_\ell=\begin{pmatrix}
  1-a_\ell\Delta t^2 & d_\ell\Delta t\\
  -a_\ell\Delta t & d_\ell
 \end{pmatrix}.
 \label{eq:modal-step}
\end{equation}
The eigenvalues $\mu_\pm$ of $M_\ell$ are the amplification factors
for one step. Its characteristic polynomial $F_\ell(\mu)=\det(\mu I-M_\ell)$
gives
\begin{equation}
 F_\ell(\mu)=(\mu-1)(\mu-d_\ell)+a_\ell\Delta t^2\mu=0.
 \label{eq:modal-characteristic}
\end{equation}
When $\lambda_\ell>0$ and $a_\ell<0$, this monic quadratic satisfies
$F_\ell(1)=a_\ell\Delta t^2<0$, so its two real roots lie on
opposite sides of $1$. At the larger root, $\mu_+>1$,
$F_\ell'(\mu_+)=\mu_+-\mu_-$ and
$(\partial_\tau F_\ell)(\mu_+)=-\xi\lambda_\ell\Delta t(\mu_+-1)$.
Implicit differentiation at fixed $p$, $\xi$, and $\Delta t$ gives
\begin{equation}
 \frac{\partial\mu_+}{\partial\tau}
 =\xi\lambda_\ell\Delta t\,
 \frac{\mu_+-1}{\mu_+-\mu_-}>0.
 \label{eq:modal-amplification}
\end{equation}
A longer lead thus increases the per-step growth along this unstable
direction. More generally, for $\lambda_\ell>0$ and $\tau>0$,
$\mu_+\mu_-=\det M_\ell=d_\ell>1$, so at least one amplification
factor has modulus greater than one. When $a_\ell>0$ and the roots
form a nonreal conjugate pair, both have modulus $\sqrt{d_\ell}$,
giving oscillatory growth.

For $\lambda_\ell<0$, $\tau>0$, and $p\in[0,1]$, we have $a_\ell>0$
and $d_\ell<1$. By the quadratic Schur--Jury criterion, both roots
lie strictly inside the unit circle if and only if $F_\ell(1)>0$,
$1-d_\ell>0$, and $F_\ell(-1)>0$~\cite{Jury1962}. The first two
inequalities hold under these assumptions. The third reduces to
\begin{equation}
 a_\ell\Delta t^2+2\xi|\lambda_\ell|\tau\Delta t<4.
 \label{eq:negative_mode_condition}
\end{equation}
Under this condition, repeated application of the same fixed-pump
interior update damps perturbations in the mode. When a predicted
coordinate saturates or a wall impact resets a momentum, the
coordinatewise operation can couple modes that previously evolved
independently.

The same eigenvectors determine the quadratic contribution to the
Ising energy. For a binary readout $\boldsymbol{s}$,
Eq.~\eqref{eq:ising} becomes
\begin{equation}
 E(\boldsymbol{s})=-\tfrac12\sum_{\ell=1}^{N}\lambda_\ell
 (\boldsymbol{v}_\ell^{\mathsf T}\boldsymbol{s})^2
 -\boldsymbol{h}^{\mathsf T}\boldsymbol{s}.
 \label{eq:binary-spectrum}
\end{equation}
The squared projections sum to $\|\boldsymbol{s}\|_2^2=N$. Transferring
projection weight from modes with smaller eigenvalues to those with larger
eigenvalues lowers the quadratic coupling energy. The static field
contributes separately through $-\boldsymbol{h}^{\mathsf T}\boldsymbol{s}$.
Growth along modes with larger eigenvalues may therefore favor lower
coupling energy at readout if the corresponding spin correlations persist
through saturation. Bifurcation studies of continuous Ising
solvers likewise relate the binary solution to the branch followed
during evolution~\cite{Wang2023Bifurcation,Lamers2024Continuation}.

For PLdSB, the effect is governed by predicted zero crossings.
If $x_{k,i}y_{k,i}<0$, the linear estimate of the time to a crossing
is $-x_{k,i}/y_{k,i}$. When $0<-x_{k,i}/y_{k,i}<\tau$, the coupling
already uses the sign opposite to $s_i=\operatorname{sgn}(x_{k,i})$.
Relative to the current sign, this changes the contribution of site
$i$ to the field at site $j$ by $-2J_{ji}s_i$ before multiplication
by $\xi$.

To relate this field change to the Ising energy, consider two distinct
spins $i$ and $j$ in the current binary configuration $\boldsymbol{s}$.
Reversing spin $i$ alone costs $\Delta E_i=2s_i(J\boldsymbol{s}
+\boldsymbol{h})_i$. Reversing both spins gives
\begin{equation}
 \Delta E_{ij}
 =\Delta E_i+\Delta E_j-4J_{ij}s_i s_j.
 \label{eq:pair-flip}
\end{equation}
When both single flips raise the energy, their joint reversal lowers
it exactly when $4J_{ij}s_i s_j>\Delta E_i+\Delta E_j$. If
$J_{ij}s_i s_j\leq0$, the two positive costs cannot be offset.
If spin $i$ alone flips, the cost of subsequently flipping spin $j$ is
$\Delta E_j-4J_{ij}s_i s_j$. At fixed oscillator positions, a predicted sign reversal at $i$ changes its
contribution to the field at its neighbor $j$ while leaving the binary
readout and its Ising energy unchanged.

In PLbSB and PLdSB, the wall rule identifies
which binary configurations can persist at rest. At a fully saturated
resting state, $\boldsymbol{x}=\boldsymbol{s}$ and
$\boldsymbol{y}=\boldsymbol{0}$, so $\boldsymbol{q}=\boldsymbol{s}$.
With $p=1$, the state persists precisely when the force at each wall
points outward or vanishes, giving
\begin{equation}
 s_i(J\boldsymbol{s}+\boldsymbol{h})_i\geq0
 \qquad\text{for all }i.
 \label{eq:saturated_state}
\end{equation}
The left-hand side is $\Delta E_i/2$, so no single-spin flip lowers
the energy. Phase leading therefore preserves the fully saturated resting
configurations of the corresponding baseline at the final pump value.

\begin{figure}[!htbp]
 \centering
 \includegraphics[width=.80\textwidth]{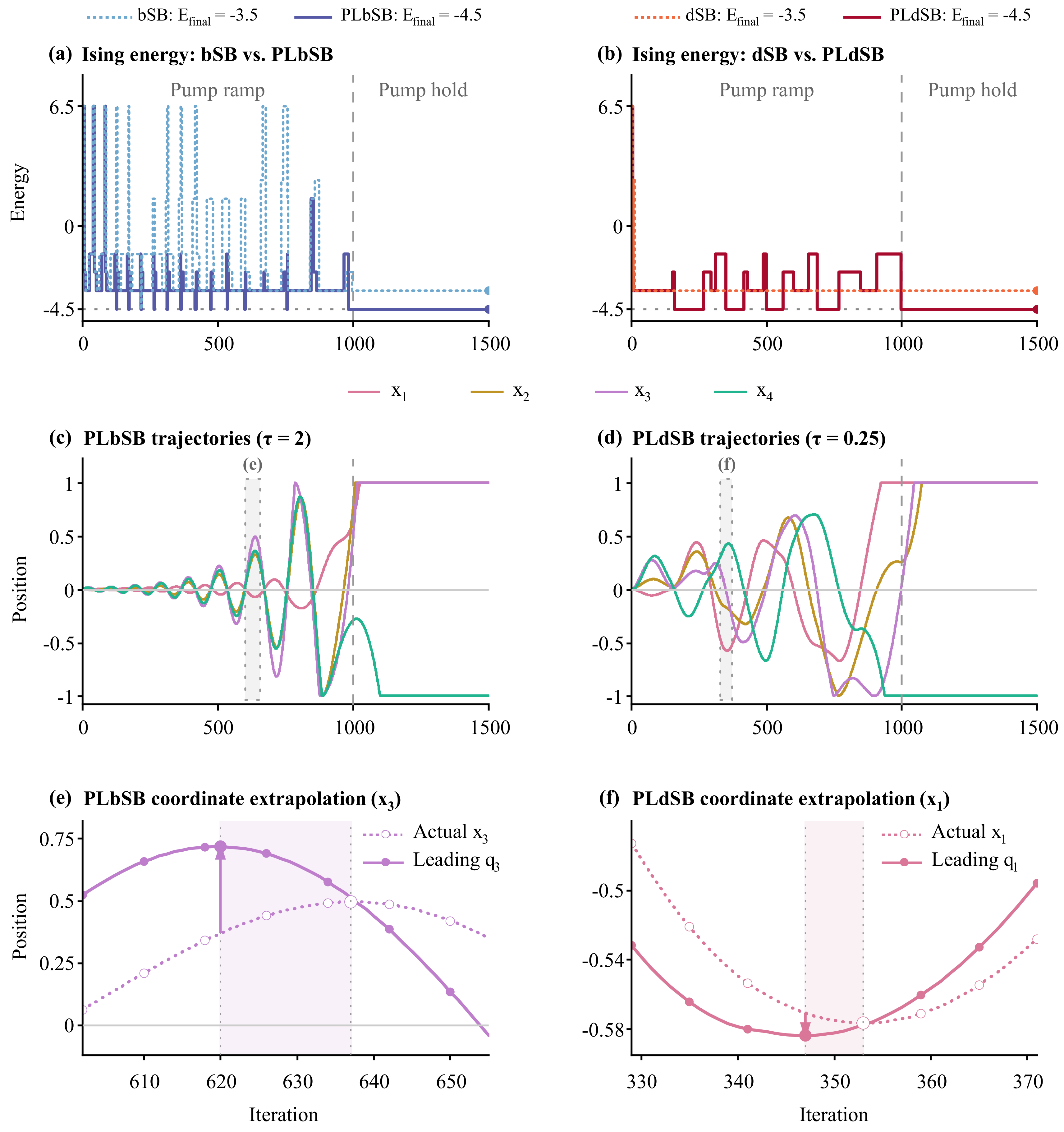}
 \caption{Ising energy and oscillator trajectories under phase-leading coupling.
 The four-spin coupling matrix is symmetric with zero diagonal and
 $J_{12}=0.5$, $J_{13}=1$, $J_{14}=-2$, $J_{23}=2$,
 $J_{24}=-0.5$ and $J_{34}=1.5$, with $\boldsymbol h=\boldsymbol0$.
 (a,b) Ising energies of the binary readouts over 1000 pump-ramp iterations
 and 500 hold iterations at $p=1$. Vertical dashed lines separate the stages;
 horizontal dotted lines mark the exact minimum $-4.5$, obtained by
 enumerating all 16 spin configurations.
 (c,d) PLbSB and PLdSB positions, with boxes marking the windows
 enlarged in (e,f).
 (e) Within the window shown, the predicted and actual positions of PLbSB
 spin 3 peak at iterations 620 and 637, respectively. (f) The predicted and
 actual positions of PLdSB spin 1 reach their local minima at iterations 347
 and 353, respectively.
 PLbSB and PLdSB retain their final configurations from iterations
 981 and 998.
 The ballistic pair uses $(\xi,\Delta t)=(0.03,0.08)$ with
 $\tau=0$ or $2$; the discrete pair uses $(0.05,0.04)$ with
 $\tau=0$ or $0.25$.
 All trajectories are evolved on a CPU from the same prescribed initial state.}
 \label{fig:mechanism}
\end{figure}

The four-spin trajectories in Figure~\ref{fig:mechanism} show how
successive flips can cross an intermediate increase in binary energy.
On their final approach to the optimum, both PLSB trajectories give
the same binary readout, $(+1,-1,-1,-1)$. This configuration is a
strict one-spin minimum of energy $-3.5$, reached while the pump is
still rising and the oscillators are still in motion.
Flipping spin 2 alone costs $2$ and flipping spin 3 alone costs $5$.
Since $J_{23}s_2s_3=2$, Eq.~\eqref{eq:pair-flip} gives a joint cost
of $2+5-4\times2=-1$. Both trajectories flip spin 2 and then spin 3,
passing through energy $-1.5$ before reaching the exact minimum of
$-4.5$. PLbSB retains this configuration from iteration 981 and PLdSB
from iteration 998, through the subsequent 500-iteration hold at $p=1$. The bSB
trajectory also visits the optimum earlier in the run. Both baselines
finish at strict one-spin minima of energy $-3.5$.

Figure~\ref{fig:mechanism}(e) shows the predicted position of PLbSB
spin 3 peaking at iteration 620, before the actual position peaks
at 637. In panel (f), the predicted and actual positions of PLdSB
spin 1 reach their minima at 347 and 353, respectively. Both stay
negative throughout this window and supply the same sign. A change
in the discrete field occurs later in the same PLdSB trajectory.
During the final transition, the predicted position of spin 2 becomes
positive at iteration 901 and its actual position at 907. Over
iterations 901--906, the field at spin 3 is $+1.5$ with predicted
signs and $-2.5$ with current signs evaluated at the same states,
before scaling by $\xi$. The predicted signs turn the net force on
spin 3 inward at iteration 901. At iteration 902 the oscillator has left its negative wall, while the
readout energy is still $-3.5$.

\FloatBarrier
\subsection{Endogenous parameters and computational cost}
\label{sec:plsb_parameters}

PLSB calculates the coupling scale $\xi$, the lead-time portfolio and
a base integration step from each input instance before evolution,
without preliminary trial solves. For each variant, the rules in
Supplementary Section~S1 use interaction strengths and local field
magnitudes to adapt these numerical scales to different graph structures.

With $B>1$, the endogenous portfolio assigns zero lead to some
trajectories and positive leads to the others. Each variant determines
the step $\Delta t_b$ of trajectory $b$ in Algorithm~\ref{alg:plsb}
from its own instance-dependent base step $\Delta t_{\mathrm{base}}$.
For PLbSB, one bound on the base step comes from the stability condition
for negative-eigenvalue modes in Eq.~\eqref{eq:negative_mode_condition},
evaluated at the largest assigned lead. When the sums of the absolute
coupling weights differ across rows of $J$, the steps $\Delta t_b$ can
vary across trajectories, with $\Delta t_{\mathrm{base}}$ as their upper
limit. PLdSB sets $\Delta t_b=\Delta t_{\mathrm{base}}$ for every
trajectory in the batch.

Forming the predictor requires $O(NB)$ elementwise operations and at
most $O(NB)$ temporary storage. Each iteration multiplies $J$ once by
the $N\times B$ array of coupling inputs, preserving the parallel
matrix-based computation used in SB
implementations~\cite{Tatsumura2019FPGA,Tatsumura2021Scaleout}. Including
the elementwise updates, the work per trajectory is $O(N^2)$ with dense
storage and $O(\operatorname{nnz}(J)+N)$ with sparse storage, where
$\operatorname{nnz}(J)$ is the number of nonzero entries in $J$. The
corresponding costs per batch iteration are $O(N^2B)$ and
$O((\operatorname{nnz}(J)+N)B)$. The instance statistics, including the
smallest and largest eigenvalues of $J$, are computed once per solver
call and count toward the reported batch runtime.
\FloatBarrier

\section{Experiments and discussion}

\subsection{Experimental design and implementation}
\label{sec:experimental_setup}

We compare the complete solvers in terms of estimated time to solution and
final-solution quality.
The ballistic comparison includes bSB, its tabu-enhanced variant TEbSB
and PLbSB. The corresponding discrete solvers are dSB, TEdSB and PLdSB.

The 31 instances in Table~\ref{tab:tts_main} comprise 21 Max-Cut graphs
(G1--G10 and G21--G30 from Gset, together with K2000) and ten Beasley
QUBO instances (bqp2500-1 through bqp2500-10)~\cite{Burer2002,Benlic2013,Beasley1990,Beasley1998BQP,Inagaki2016}.
The Max-Cut graphs have 800 or 2000 vertices, and the QUBO instances
have 2500 variables. Each run contributes the best objective value
among the final configurations in its batch. We use this value to
determine whether the run reaches the benchmark target and, on selected
Max-Cut graphs, to measure how far it falls short when it misses.

To isolate the contribution of prediction to final-solution quality,
we compare a fixed positive lead with zero lead in each family at
matched coupling scales, integration steps and initial states.
Additional configurations test the parameter rules and compare fixed
and instance-dependent lead-time portfolios. A lead-time sweep then
measures how final-solution quality varies with $\tau$ while the other
settings are held fixed.

All experiments in this section were run on a Linux server with eight
vCPUs backed by a 2.5~GHz Intel Xeon Cascade Lake processor, 32~GiB of
system memory and an NVIDIA T4 GPU with 16~GB of device memory.
The component ablation and lead-time sweep used Python~3.12.3, with
PyTorch~2.11.0 and CUDA~12.8 for GPU evolution and NumPy~2.5.3 and
SciPy~1.18.1 for data processing and parameter calculation.
Further experimental details are provided in Supplementary Section~S2.

\subsection{Benchmark performance}
\label{sec:benchmark_performance}

For each solver and instance in Table~\ref{tab:tts_main}, we estimate
time to solution from 100 independent runs. We record the duration of
each complete solver call and whether its best final configuration
attains the target. In the production phase of each run, the solver
evolves a batch of $B=128$ trajectories in parallel. This phase lasts
10,000 iterations for bSB, dSB, PLbSB and PLdSB. For bSB and dSB, the
candidate integration steps are $0.25$, $0.5$, $0.75$, $1$ and
$1.25$~\cite{Goto2021}. We test each candidate for 1000 iterations.
PLbSB and PLdSB calculate their parameters directly using the rules
in Section~\ref{sec:plsb_parameters}.

\begin{table}[!htb]
\begingroup
\setlength{\tabcolsep}{3pt}
\renewcommand{\arraystretch}{1.08}
\fontsize{9pt}{11pt}\selectfont
\caption{Time to solution on the benchmark instances. Each entry gives
$\mathrm{TTS}_{99}$ in seconds, followed in parentheses by the number
of hits in 100 independent runs. Boldface marks the smallest finite
TTS within each family on each instance. A zero-hit entry is shown as
$>L$, with $L$ defined in the text. For the Gset Max-Cut instances
(G1--G10 and G21--G30), the targets are the best-known cut values
tabulated by Goudet et al.~\cite{Goudet2024LPI}. The best-known cut
value for K2000 is 33,337~\cite{Goto2021}. The Beasley QUBO
minimization targets are the negatives of the published maximization
values~\cite{Palubeckis2006}.}
\label{tab:tts_main}
\centering
\begin{tabular*}{\textwidth}{@{\extracolsep{\fill}}lrr*{3}{r}@{\hspace{1em}}*{3}{r}@{}}
\toprule
Instance & $N$ & Best-known value & \multicolumn{3}{c}{Ballistic variants} & \multicolumn{3}{c}{Discrete variants} \\
\cmidrule(lr){4-6}\cmidrule(lr){7-9}
 & & & bSB & TEbSB & PLbSB & dSB & TEdSB & PLdSB \\
\midrule
\multicolumn{9}{l}{\textit{G1--G10}}\\
G1 & 800 & $11624$ & $>649.5$ (0) & $5.303$ (82) & $\mathbf{1.397}$ (92) & $1.433$ (100) & $2.603$ (97) & $\mathbf{0.739}$ (100) \\
G2 & 800 & $11620$ & $>649.5$ (0) & $>905.3$ (0) & $\mathbf{16.72}$ (19) & $4.104$ (80) & $17.32$ (41) & $\mathbf{1.344}$ (92) \\
G3 & 800 & $11622$ & $>648.3$ (0) & $19.55$ (38) & $\mathbf{0.7597}$ (99) & $1.435$ (100) & $4.554$ (87) & $\mathbf{0.7366}$ (100) \\
G4 & 800 & $11646$ & $>649.5$ (0) & $28.98$ (28) & $\mathbf{3.08}$ (68) & $1.44$ (100) & $3.309$ (94) & $\mathbf{0.7358}$ (100) \\
G5 & 800 & $11631$ & $>649.3$ (0) & $89.95$ (10) & $\mathbf{0.7626}$ (100) & $1.433$ (100) & $5.627$ (80) & $\mathbf{0.7363}$ (100) \\
G6 & 800 & $2178$ & $>649.6$ (0) & $>914.2$ (0) & $\mathbf{0.99}$ (97) & $1.432$ (100) & $3.4$ (93) & $\mathbf{0.7442}$ (100) \\
G7 & 800 & $2006$ & $>670.4$ (0) & $175.6$ (5) & $\mathbf{0.7516}$ (100) & $1.491$ (100) & $3.22$ (94) & $\mathbf{0.7414}$ (100) \\
G8 & 800 & $2005$ & $>648.9$ (0) & $458.8$ (2) & $\mathbf{0.751}$ (100) & $1.49$ (100) & $5.403$ (82) & $\mathbf{0.7431}$ (100) \\
G9 & 800 & $2054$ & $>674.8$ (0) & $\mathbf{458.1}$ (2) & $>344.7$ (0) & $1.437$ (100) & $5.276$ (82) & $\mathbf{0.7444}$ (100) \\
G10 & 800 & $2000$ & $>671.2$ (0) & $>895.5$ (0) & $\mathbf{29.8}$ (11) & $8.277$ (55) & $21.59$ (35) & $\mathbf{3.013}$ (68) \\
\multicolumn{9}{l}{\textit{G21--G30}}\\
G21 & 800 & $931$ & $>506.2$ (0) & $>794.2$ (0) & $>259.9$ (0) & $71.22$ (7) & $53.29$ (14) & $\mathbf{35.63}$ (7) \\
G22 & 2000 & $13359$ & $>952.8$ (0) & $>1052$ (0) & $>582.9$ (0) & $22.97$ (36) & $152.2$ (7) & $\mathbf{12.29}$ (37) \\
G23 & 2000 & $13344$ & $>925.5$ (0) & $>1055$ (0) & $>585$ (0) & $5.874$ (82) & $130.8$ (8) & $\mathbf{1.769}$ (96) \\
G24 & 2000 & $13337$ & $>973.2$ (0) & $\mathbf{1029}$ (1) & $>585.3$ (0) & $29.8$ (28) & $153.9$ (7) & $\mathbf{9.228}$ (46) \\
G25 & 2000 & $13340$ & $>953.5$ (0) & $>1027$ (0) & $>585.8$ (0) & $118$ (8) & $1084$ (1) & $\mathbf{54.05}$ (10) \\
G26 & 2000 & $13328$ & $>923.3$ (0) & $>1027$ (0) & $>584.7$ (0) & $22.29$ (37) & $115.8$ (9) & $\mathbf{9.527}$ (45) \\
G27 & 2000 & $3341$ & $>995.5$ (0) & $347.8$ (3) & $\mathbf{290.5}$ (2) & $2.231$ (100) & $28.39$ (32) & $\mathbf{1.246}$ (99) \\
G28 & 2000 & $3298$ & $>949.4$ (0) & $>1030$ (0) & $\mathbf{50.43}$ (11) & $2.792$ (97) & $33.9$ (27) & $\mathbf{1.788}$ (96) \\
G29 & 2000 & $3405$ & $>977.1$ (0) & $>1031$ (0) & $>583.7$ (0) & $9.339$ (66) & $105.7$ (10) & $\mathbf{6.116}$ (61) \\
G30 & 2000 & $3413$ & $>929.5$ (0) & $>1034$ (0) & $>582.3$ (0) & $19.06$ (41) & $173.1$ (6) & $\mathbf{15.5}$ (31) \\
\midrule
\multicolumn{9}{l}{\textit{Beasley QUBO}}\\
bqp2500-1 & 2500 & $-1515944$ & $>3520$ (0) & $>3355$ (0) & $\mathbf{5.262}$ (100) & $7.522$ (100) & $>3379$ (0) & $\mathbf{5.214}$ (100) \\
bqp2500-2 & 2500 & $-1471392$ & $>3504$ (0) & $>3345$ (0) & $\mathbf{35.23}$ (50) & $8.796$ (98) & $>3356$ (0) & $\mathbf{5.248}$ (100) \\
bqp2500-3 & 2500 & $-1414192$ & $>3497$ (0) & $>3336$ (0) & $\mathbf{5.251}$ (100) & $7.46$ (100) & $>3359$ (0) & $\mathbf{5.188}$ (100) \\
bqp2500-4 & 2500 & $-1507701$ & $>3502$ (0) & $>3335$ (0) & $\mathbf{5.277}$ (100) & $7.498$ (100) & $>3356$ (0) & $\mathbf{5.223}$ (100) \\
bqp2500-5 & 2500 & $-1491816$ & $>3496$ (0) & $>3336$ (0) & $\mathbf{26.53}$ (60) & $7.466$ (100) & $>3357$ (0) & $\mathbf{5.204}$ (99) \\
bqp2500-6 & 2500 & $-1469162$ & $>3492$ (0) & $>3336$ (0) & $\mathbf{33.08}$ (52) & $\mathbf{7.438}$ (99) & $>3352$ (0) & $7.465$ (96) \\
bqp2500-7 & 2500 & $-1479040$ & $>3514$ (0) & $>3342$ (0) & $\mathbf{6.245}$ (98) & $7.474$ (100) & $>3366$ (0) & $\mathbf{5.258}$ (100) \\
bqp2500-8 & 2500 & $-1484199$ & $>3492$ (0) & $>3328$ (0) & $\mathbf{5.29}$ (100) & $7.446$ (100) & $>3348$ (0) & $\mathbf{5.234}$ (100) \\
bqp2500-9 & 2500 & $-1482413$ & $>3501$ (0) & $>3337$ (0) & $\mathbf{57.04}$ (35) & $21.99$ (79) & $>3355$ (0) & $\mathbf{13.7}$ (83) \\
bqp2500-10 & 2500 & $-1483355$ & $>3494$ (0) & $>3337$ (0) & $\mathbf{43.47}$ (43) & $16.8$ (87) & $>3350$ (0) & $\mathbf{16.45}$ (77) \\
\midrule
\multicolumn{9}{l}{\textit{K2000}}\\
K2000 & 2000 & $33337$ & $>3724$ (0) & $>3766$ (0) & $\mathbf{89.15}$ (29) & $30.06$ (70) & $65.99$ (43) & $\mathbf{23.34}$ (72) \\
\bottomrule
\end{tabular*}
\par\endgroup
\end{table}

\begingroup
\setlength{\emergencystretch}{3em}
TEbSB and TEdSB follow the warm-up and restart procedure of TESB and
use its candidate coupling scales $\{0.02,0.05,0.08,0.1\}$~\cite{Tao2026}.
They form the tabu pool from the final configurations of a 1000-iteration
warm-up. We test each scale for 1000 additional iterations, then
reinitialize the trajectories for 9000 production iterations. Both
solvers use $\Delta t=1$ and sample two entries per tabu update when
the pool contains at least two.
\par\endgroup

A run counts as one hit if the best final configuration in its batch
attains the best-known objective value for the instance. The observed
hit rate $\widehat p$ is the number of hits divided by 100. We define
the batch runtime as the wall-clock time for one complete solver call
and denote its mean over all 100 runs by $\bar t$. Timing includes
parameter preparation, preliminary trials, initialization, GPU setup,
evolution and objective evaluation, and excludes file input and output.
For a $99\%$ probability of at least one hit over independent runs,
the time-to-solution (TTS) estimate uses the continuous repetition
factor~\cite{Tao2026}. This gives
\begin{equation}
 \mathrm{TTS}_{99}=\bar t\,\frac{\log(0.01)}{\log(1-\widehat p)},
 \qquad 0<\widehat p<1.
 \label{eq:tts99}
\end{equation}
If all 100 runs hit the target, $\mathrm{TTS}_{99}=\bar t$. If none do,
the observed hit rate yields no finite estimate. Following the TESB
convention, we report $>L$, where the empirical threshold
$L=\bar t\log(0.01)/\log(0.99)$ is obtained by setting
$\widehat p=1/100$ in Eq.~\eqref{eq:tts99}.

In the ballistic family, PLbSB, TEbSB and bSB reach the best-known value at
least once on 22, 9 and 0 of the 31 instances, respectively. On all ten
Beasley instances and on K2000, PLbSB is the only ballistic solver to
record a hit. On the seven instances where PLbSB and TEbSB both
record hits, PLbSB has lower TTS throughout. The median ratio
$\mathrm{TTS}_{99}(\mathrm{TEbSB})/\mathrm{TTS}_{99}(\mathrm{PLbSB})$
on these seven instances is 25.73, and the corresponding median ratio
of mean batch runtimes is 2.67. On all seven instances, PLbSB takes
less time per run on average. Its higher hit rate on six of them also
reduces the estimated number of runs required.

In the discrete family, dSB and PLdSB both attain the target on all 31
instances in Table~\ref{tab:tts_main}, so their TTS estimates can be compared
directly on each instance. PLdSB has lower TTS on 30 of the 31 and shorter mean batch
runtime on all 31. The median dSB-to-PLdSB ratios across the 31
instances are 1.87 for TTS and 1.75 for mean batch runtime. PLdSB also
has lower TTS on all 21 instances where TEdSB records at least one
hit. TEdSB records no hits on the ten Beasley instances.

The hit counts help explain this TTS difference. On the 13 instances
where both dSB and PLdSB reach the target in all 100 runs, TTS equals
the mean batch runtime for each solver. This time includes step-size
trials for dSB and direct parameter calculation for PLdSB. On G29,
PLdSB hits the target in 61 of 100 runs and dSB in 66. PLdSB's
shorter mean batch runtime (1.25 versus 2.19~s) outweighs its lower
hit rate, reducing TTS from 9.34 to 6.12~s.

PLbSB thus reaches the target on more instances than either ballistic
baseline, while PLdSB generally reduces the time to targets that dSB
already reaches.

\subsection{Cut value distributions for different instances}
\label{sec:quality_distribution}

\begin{figure}[!htb]
 \centering
 \includegraphics[width=.90\textwidth]{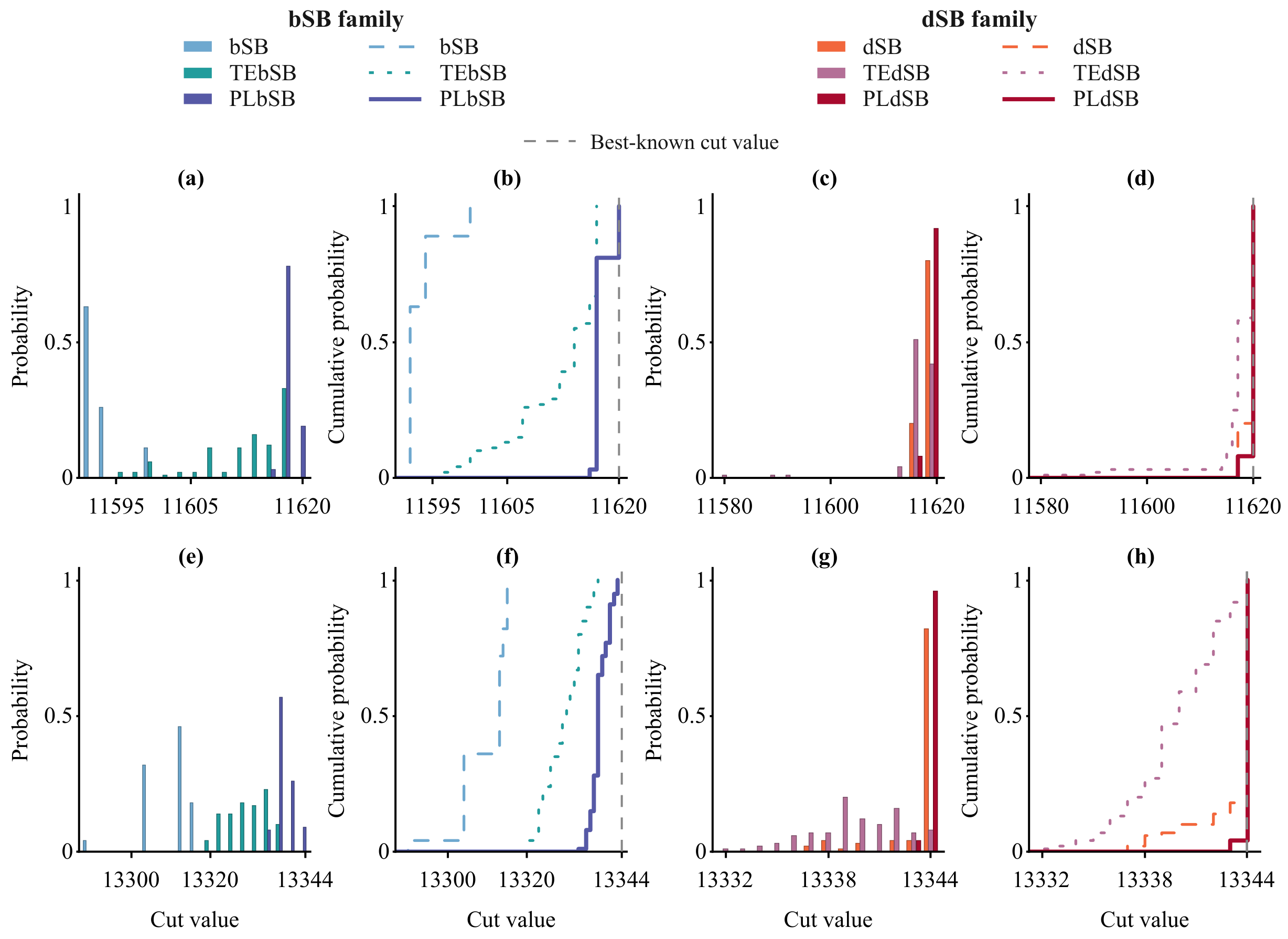}
 \caption{Distributions of cut values across independent runs.
 The top row (a--d) shows G2 and the bottom row (e--h) shows G23.
 In each row, the first two panels compare the ballistic variants and
 the last two compare the discrete variants.
 We performed 100 independent runs of each solver on each graph,
 with integration steps, coupling scales and iteration schedules set
 as described in Section~\ref{sec:benchmark_performance}. In each
 run, we evolved 128 trajectories in parallel and recorded the
 largest of their final cut values. For each solver and graph, the histogram and the empirical cumulative
 distribution use the same 100 observations.
 Histograms in (a), (c), (e) and (g) show the fraction of runs in each
 bin. Within each panel, the three methods share bins chosen to cover
 the range from the lowest observed cut to the best-known cut.
 In the adjacent panels, the empirical cumulative distribution at $c$
 gives the fraction of runs with a cut value at most $c$. Each cumulative distribution curve is plotted up to the largest cut value
 observed for that solver. Gray dashed
 vertical lines in these panels mark the best-known cut values of
 11,620 for G2 and 13,344 for G23.}
 \label{fig:quality_distribution}
\end{figure}

On G2, Table~\ref{tab:tts_main} records zero hits for both bSB and
TEbSB. To see how close they came to the best-known cut, we examine
the final cut values from the same runs.
Figure~\ref{fig:quality_distribution} shows these distributions for
all six solvers on G2 and G23. We use these two instances because they
clearly illustrate the differences in solution quality between the
phase-leading variants and their baselines.

The cut deficit $C_{\mathrm{best}}-C$
is the difference in cut units between the best-known value for the
instance and the final cut value of a run. On G2, the mean cut
deficits are 26.60 for bSB, 7.91 for TEbSB and 2.46 for PLbSB.
All 100 runs of PLbSB return cut values between 11,616 and the
best-known value of 11,620.

On G23, all three ballistic solvers miss the best-known cut of 13,344
in every run. The mean deficits are 34.34 for bSB, 14.65 for TEbSB
and 5.53 for PLbSB. The empirical cumulative distributions in
Figure~\ref{fig:quality_distribution}(f) show that PLbSB matches or
exceeds 13,338, the highest cut value found by TEbSB, in 72 of its
100 runs.

For both dSB and PLdSB, the median cut value equals the best-known value
on G2 and G23. On G2, every miss by either solver falls three cut units
short. PLdSB misses the target eight times, compared with 20 times for
dSB. Over all 100 runs, the mean deficits are therefore 0.24 for PLdSB
and 0.60 for dSB. On G23, PLdSB misses less often than dSB and comes
closer to the target when it does miss. Each of its four misses falls
one cut unit short, whereas the 18 dSB misses fall short by 3.72 units
on average. Over all 100 runs, the mean deficits are 0.67 for dSB,
4.26 for TEdSB and 0.04 for PLdSB.

On G23, even among runs that miss the best-known value, each PLSB variant
returns a larger cut on average than either baseline in its family.

\FloatBarrier
\subsection{Ablation of phase-leading coupling and parameter assignment}
\label{sec:component_ablation}

On G2 and G23, the complete PLSB solvers yield smaller mean cut
deficits than their respective baselines. They differ from bSB and dSB
in both their coupling rules and their numerical settings. To
distinguish these effects, we apply the PLSB parameter rules at zero
lead and use that configuration as the control for phase-leading
coupling across all 31 benchmark instances. To compare Max-Cut and
QUBO results on a common scale, we express each objective gap as a
percentage of the magnitude of the corresponding best-known value and
give each instance equal weight in the mean.

\begin{figure}[!htb]
 \centering
 \includegraphics[width=\textwidth]{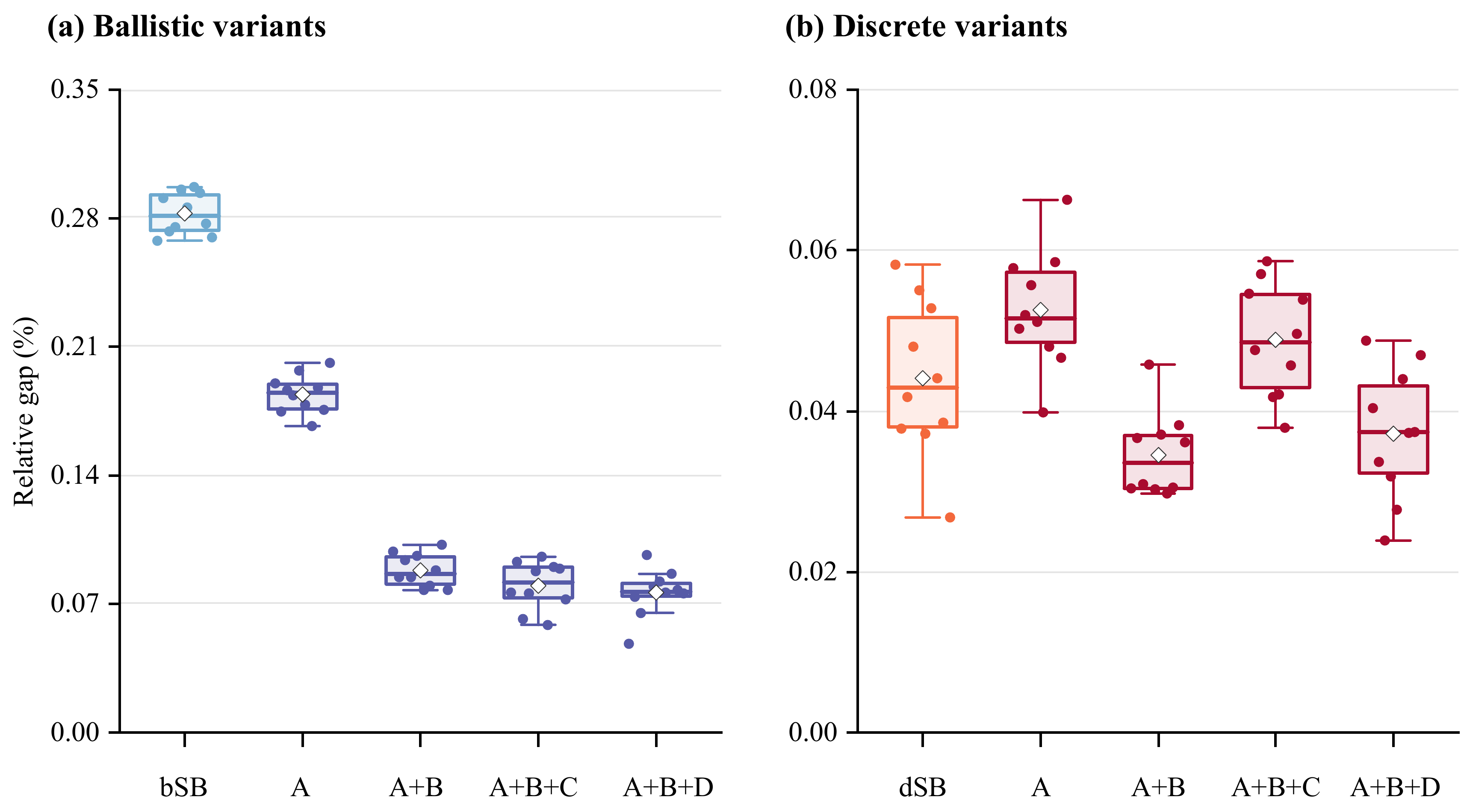}
 \caption{Component ablation of phase-leading coupling and parameter
 assignment. Within the ballistic (a) and discrete (b) families,
 color distinguishes the bSB or dSB baseline from the four configurations
 using PLSB parameter rules. Each configuration uses ten independent
 runs per instance, each with 128 trajectories evolved for 1000
 iterations. In their step-size trials, bSB and dSB evolve
 100 trajectories for 100 iterations per candidate step. Within each
 family, configurations share the initial positions and momenta for a
 given instance and run index. A and A+B also share $\xi$ and the
 actual step $\Delta t_b$ of each trajectory $b$. Each point is the
 equally weighted mean relative gap over the 31 instances for one run
 index. The relative gaps, expressed as percentages, are
 $100(C_{\mathrm{best}}-C)/|C_{\mathrm{best}}|$ for Max-Cut and
 $100(F_Q-F_{Q,\mathrm{best}})/|F_{Q,\mathrm{best}}|$ for QUBO, using
 the best final objective in each run and the best-known value for the
 instance. Boxes span the first to third quartiles, center lines mark
 medians, and diamonds mark means. Whiskers extend to the most extreme
 observations within 1.5 interquartile ranges of the box.}
 \label{fig:component_ablation}
\end{figure}

Configuration A in Table~\ref{tab:ablation_components} provides the
zero-lead control for A+B in Figure~\ref{fig:component_ablation}.
It retains the original bSB or dSB coupling ($\tau=0$) and uses the
PLSB rules to set the coupling scale and integration steps. In A+B,
component B introduces prediction at one positive lead time shared by
all trajectories. In A+B+C and A+B+D, the 128 trajectories are divided
into eight groups of 16, each using one lead time throughout the run.
One group uses zero lead. For the other seven groups, C uses the same
positive lead times on every instance and D computes them for each
instance.

\begin{table}[!htb]
 \centering
 \small
 \caption{Components of the PLSB ablation study. The bSB and dSB
 baselines select their integration steps in preliminary trials. A+B+D denotes the full
 PLSB solver in each family.}
 \label{tab:ablation_components}
 \renewcommand{\arraystretch}{1.12}
 \begin{tabular}{@{}>{\raggedright\arraybackslash}p{0.07\textwidth}>{\raggedright\arraybackslash}p{0.24\textwidth}>{\raggedright\arraybackslash}p{0.61\textwidth}@{}}
 \toprule
 Code & Component & Change to the solver \\
 \midrule
 A & Endogenous parameter rules &
 Use the PLSB parameter rules in Section~\ref{sec:plsb_parameters} to
 determine the coupling scale $\xi$ and integration steps $\{\Delta t_b\}$
 for each lead setting. In these ablations, the resulting values are
 identical for corresponding trajectories in A and A+B. \\
 B & Phase-leading coupling &
 Use the bounded predicted position $\boldsymbol{q}_k$ as the coupling
 input for PLbSB and its elementwise sign for PLdSB. In A+B, all
 trajectories use $\tau=0.25$ for PLbSB or $\tau=0.05$ for PLdSB. \\
 C & Fixed lead-time portfolio &
 On every instance, assign 16 trajectories to each of the fixed lead
 times 0, 0.005, 0.05, 0.1, 0.25, 0.5, 1 and 2. \\
 D & Instance-dependent lead-time portfolio &
 Use the portfolio from Section~\ref{sec:plsb_parameters} for eight
 groups of 16 trajectories. The first group uses zero lead. The positive
 lead times of the other seven groups form a geometric progression over
 the interval computed for the instance. \\
 \bottomrule
 \end{tabular}
\end{table}

With zero lead, applying the PLSB parameter rules lowers the ballistic
mean relative gap from $0.2825\%$ for bSB to $0.1842\%$ for A.
In the discrete family, the same change raises the mean gap from
$0.0440\%$ for dSB to $0.0526\%$ for A.

With those numerical settings held fixed, adding phase-leading coupling
(component B) lowers the mean gap to $0.0883\%$ in the ballistic family
and $0.0346\%$ in the discrete family. Relative to A in each family,
these are reductions of $52.0\%$ and $34.3\%$, respectively. The
31-instance mean is lower with A+B in all ten paired comparisons in
both families. When the ten runs are averaged within each instance,
the ballistic gap falls on 28 instances and is unchanged on three.
The discrete gap falls on 18, is unchanged on three and rises on ten.
At zero momentum the predicted and actual positions coincide, so A
and A+B share the fully saturated resting configurations given by
Eq.~\eqref{eq:saturated_state} at $p=1$. Their difference in final
quality arises during motion, when prediction can change the coupling
field that drives the next update.

Switching from the fixed portfolio in A+B+C to the instance-dependent
portfolio in A+B+D preserves the group sizes and, in PLbSB, also
changes the integration steps. The mean gap falls from $0.0801\%$ to
$0.0762\%$ for PLbSB and from $0.0489\%$ to $0.0372\%$ for PLdSB.

These ablation results show that phase-leading coupling directly improves
mean solution quality in both solver families. The endogenous parameter
rules adjust the coupling scale, lead times and integration steps for
each instance. The aim is to support robust use of phase-leading
coupling across different graph structures.

\FloatBarrier
\subsection{Effect of lead time on solution quality}
\label{sec:tau_ablation}

\begin{figure}[!htb]
 \centering
 \includegraphics[width=.95\textwidth]{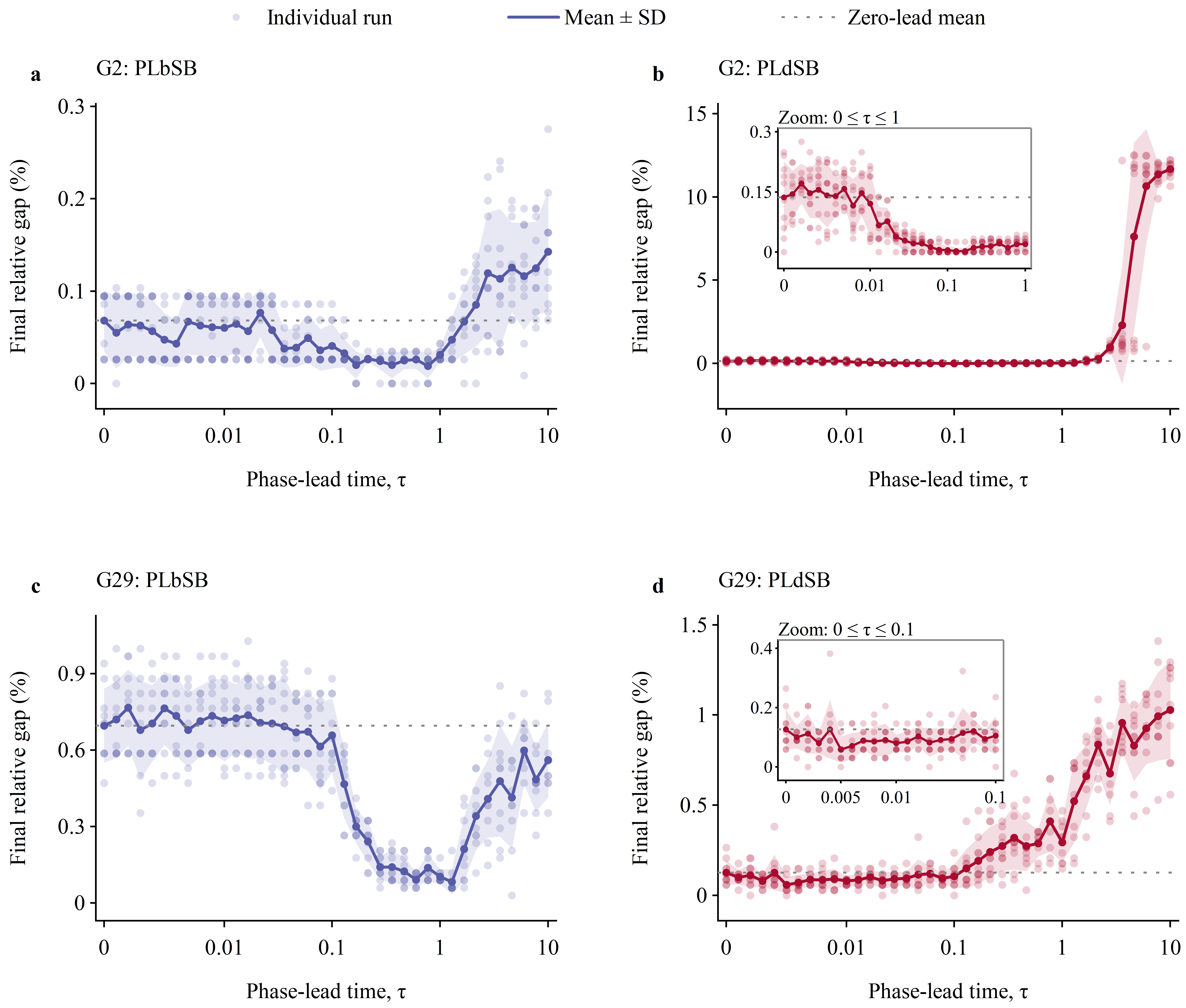}
 \caption{Relative gap as a function of lead time. The top and bottom
 rows show G2 and G29, respectively, with PLbSB on the left and PLdSB
 on the right. Each setting uses ten independent runs of 1000 iterations
 with a common $\tau$ for all 128 trajectories. Each run shares its
 initial positions and momenta, coupling scale and trajectory-specific
 steps $\Delta t_b$ with its zero-lead control. For trajectory $b$,
 $\tau/\Delta t_b$ expresses the prediction horizon in units of its
 integration step. Points give the percentage gap
 $100(C_{\mathrm{best}}-C)/|C_{\mathrm{best}}|$, where $C$ is the best
 final cut value in a run and $C_{\mathrm{best}}$ is the best-known cut
 value. Solid lines show means, bands extend one sample standard
 deviation above and below each mean, and dotted lines mark the zero-lead
 means. The 38 sampled lead times are spaced by 0.001 on $[0,0.01]$,
 0.01 on $(0.01,0.1]$, 0.1 on $(0.1,1]$ and 1 on $(1,10]$. Samples
 appear at equal horizontal spacing, with ticks labeled by actual lead
 time. Insets enlarge the short-lead ranges for PLdSB.}
 \label{fig:tau_ablation}
\end{figure}

In Section~\ref{sec:component_ablation}, configuration A+B uses
one fixed positive lead time for each solver family. To examine how final
cut quality depends on that choice, we vary $\tau$ on G2 and G29 while
holding the other numerical settings fixed. We use these two instances
because they clearly illustrate the distinct lead-time responses of
PLbSB and PLdSB. Figure~\ref{fig:tau_ablation}
shows the mean relative gap at each of the 38 lead times from 0 to 10.
G2 has 800 vertices and unit edge weights. G29 has 2000 vertices and
edge weights of $+1$ and $-1$.

For PLbSB, the lowest sampled mean gaps are $0.0189\%$ at $\tau=0.9$
on G2 and $0.0822\%$ at $\tau=2$ on G29. The corresponding zero-lead
means are $0.0680\%$ and $0.6960\%$. On G29, all ten runs improve on
their paired zero-lead controls at each of the 11 sampled leads from
0.3 to 4.

In the PLbSB interior update, the lead controls the strength of
velocity feedback. For a mode with a positive coupling eigenvalue and
negative stiffness, Eq.~\eqref{eq:modal-amplification} shows that a
longer lead increases the per-step growth factor $\mu_+$ at fixed
pump, coupling scale and integration step. Equations~\eqref{eq:maxcut}
and~\eqref{eq:binary-spectrum} express the cut value in terms of the
squared projections of the final binary spin vector onto the
eigenvectors of $J$. Growth in the continuous dynamics can therefore
favor a larger cut if, at readout, it shifts this weight from modes
with smaller eigenvalues to those with larger ones.

For modes with negative coupling eigenvalues, a longer lead tightens
the damping condition in Eq.~\eqref{eq:negative_mode_condition}.
The full PLbSB solver uses this condition at the largest assigned
lead to bound its base step. The sweep retains each trajectory's
zero-lead step. At $\tau=2$ on G29, where PLbSB reaches its lowest sampled mean gap, all
recorded integration steps violate the local damping condition in
Eq.~\eqref{eq:negative_mode_condition} for the mode with the smallest
eigenvalue of $J$ throughout $p\in[0,1]$. At any fixed pump value in this
range, the interior update has a real amplification factor below $-1$.
Perturbations along the corresponding eigendirection grow with alternating
sign under repeated application of this fixed-pump interior update.

For PLdSB, a prediction changes a site's contribution to the coupling
field only if it changes the sign used at that site. On both graphs,
PLdSB reaches its lowest sampled mean gap at leads shorter than one
integration step. On G2 the minimum is $0.0026\%$ at
both $\tau=0.2$ and $\tau=0.3$. On G29 it is $0.0587\%$ at
$\tau=0.005$. Applying the G2 value $\tau=0.2$ to G29 gives a mean
gap of $0.1498\%$, above the zero-lead mean of $0.1263\%$. At the
longest lead tested, $\tau=10$, all ten PLdSB runs on each graph
return smaller cuts than their paired zero-lead controls.

For a PLdSB oscillator moving toward zero ($x_{k,i}y_{k,i}<0$), the
predicted sign is opposite to the current sign when
$\tau>-x_{k,i}/y_{k,i}$. Even a lead shorter than one integration step can therefore reverse an
oscillator's contribution to a neighbor's coupling field while the sign of
its actual position remains unchanged. If flipping either spin alone raises
the Ising energy and flipping both lowers it, Eq.~\eqref{eq:pair-flip}
shows that the first flip makes the second energetically favorable. By
introducing the corresponding field change early, the predicted sign may
facilitate successive reversals of the two spins.

At a given state, a longer lead can produce more predicted sign reversals.
If an oscillator slows or turns and retains its sign throughout the
prediction interval, the predicted field change may favor a neighboring
spin reversal that would increase the Ising energy if performed alone.

In the ablations, a fixed positive lead in each family lowers
the mean relative gap across the 31 instances. In the sweep, the lead
giving the lowest sampled mean gap on G29 is longer than on G2 for
PLbSB and shorter for PLdSB. These shifts motivate the
instance-dependent range of positive lead times in
Section~\ref{sec:plsb_parameters}. Within a batch, different leads
sample different feedback strengths in PLbSB and different sets of
predicted sign reversals in PLdSB.

On the Max-Cut benchmarks, we assess a partition by its cut value.
In SNP-based QHap-fast, graph partitions guide the assignment of
alleles to haplotypes. We next test whether replacing bSB coupling
with PLbSB coupling in this partitioning step improves phasing accuracy.

\FloatBarrier
\section{Application of PLSB to haplotype phasing}
\label{sec:haplotype}

Haplotype phasing determines how alleles at heterozygous variant sites are
distributed between homologous chromosomes, enabling the reconstruction of
individual haplotypes. These relationships can be inferred from sequencing
reads, which are base sequences obtained from DNA fragments. Read-based
phasing methods use alleles observed together on individual reads as
evidence of their shared chromosomal
origin~\cite{martin2016whatshap,Edge2017HapCUT2}. The SNP-based QHap-fast
workflow represents this evidence as a weighted graph, in which each vertex
represents a heterozygous site. The edge weight $W_{ij}$ combines evidence
from reads spanning sites $i$ and $j$, taking the observed alleles and their
base-call qualities into account~\cite{Zhang2026QHap}.

Consider exchanging the alleles between the two haplotypes at a subset
of sites. For a pair joined by an edge, the exchange reverses the relative
phase exactly when the edge crosses the cut, because only one of its
two sites belongs to the subset.
A positive $W_{ij}$ favors this change, and a negative $W_{ij}$ favors
retaining the initial relative phase. The cut weight in
Eq.~\eqref{eq:maxcut} therefore measures the net gain in pairwise read
support over the initial assignment. QHap-fast uses bSB to search for
a maximum-weight cut in each connected component.

\subsection{Integrating PLbSB into QHap-fast}
\label{sec:haplotype_workflows}

We use QHap's HG002 chromosome-22 CycloneSEQ dataset. It comprises
aligned reads and 28,657 heterozygous SNPs in CHM13v2.0 coordinates.
The eight non-isolated components contain 28,656 SNPs, with 16,047
in the largest. Both comparisons use the same input data, initial
haplotypes and initial component graphs.

\begin{figure}[!htb]
 \centering
 \includegraphics[width=\textwidth]{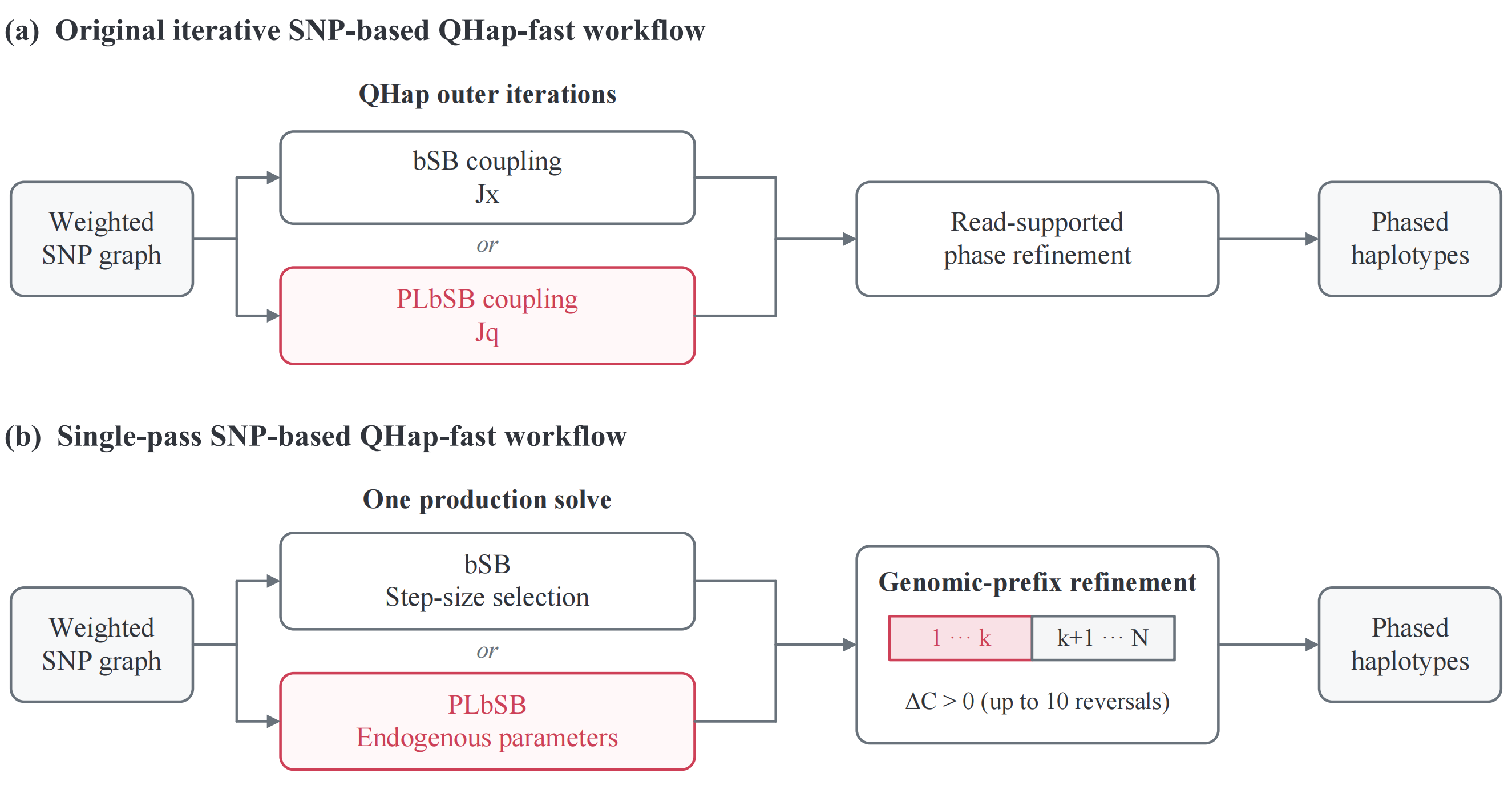}
 \caption{Integration of PLbSB into SNP-based QHap-fast.
 (a) Original iterative workflow. Replacement of bSB coupling by
 PLbSB coupling.
 Both alternatives retain QHap's coupling normalization and use
 $\Delta t=1$.
 PLbSB uses the fixed lead-time portfolio
 $10^{-3}\{0,0.005,0.05,0.1,0.25,0.5,1,2\}$,
 with 16 trajectories assigned to each lead.
 (b) Single-pass workflow. One production solve per connected component
 followed by the same genomic-prefix refinement for both solvers.
 PLbSB uses the endogenous parameter rules described in
 Section~\ref{sec:plsb_parameters}, whereas bSB
 selects its integration step from $\{0.25,0.5,0.75,1,1.25\}$, using 10\% of
 the production iterations for each trial.
 Prefix refinement accepts at most ten reversals per component.
 The solver boxes in each panel denote alternatives.}
 \label{fig:qhap_workflow}
\end{figure}

Figure~\ref{fig:qhap_workflow}(a) tests the coupling rule within the
original iterative workflow. For each accepted cut, QHap records the
sites on the smaller side. It reverses the signs of the crossing edge
weights so that the next cut is scored relative to the updated
assignment. After the last round, QHap exchanges the initial allele
assignments at sites recorded an odd number of times.

In the partitioning step, bSB evaluates the coupling field at the current
oscillator positions, whereas PLbSB uses the bounded predicted positions.
PLbSB uses the fixed lead-time portfolio in
Figure~\ref{fig:qhap_workflow}(a), with a maximum lead time of $0.002$.
Both configurations retain QHap's coupling normalization, integration step
and read-supported phase refinement.

In the single-pass workflow shown in Figure~\ref{fig:qhap_workflow}(b),
we replace the outer iterations with one production solve per connected
component, using either bSB or PLbSB. Here PLbSB calculates its parameters
from the component graph as described in Section~\ref{sec:plsb_parameters}.
We apply the same
genomic-prefix refinement to the partition returned by either solver.
An internally consistent segment can still have the wrong orientation
relative to the rest of the component. Reversing a prefix changes
the relative orientation across one genomic boundary while preserving
phase relationships within each part.

Order the $N$ vertices of a component by genomic position. Let $s_i$
denote the spin at site $i$ and let $W$ be the weighted adjacency
matrix, with $J=-W$. Reversing the spins in the prefix
$A=\{1,\ldots,k\}$, $1\leq k<N$, changes the cut value by

\begin{equation}
 \Delta C(A)=-\sum_{i\in A,\,j\notin A}J_{ij}s_i s_j.
 \label{eq:prefix_gain}
\end{equation}

An edge $(i,j)$ with $i<j$ contributes $-J_{ij}s_i s_j$ to the gain
at every boundary $i\leq k<j$. We add this term at $i$ and subtract
it at $j$ in a difference array. A prefix sum then gives all boundary
gains in $O(|\mathcal E|+N)$ time per scan, where $\mathcal E$ is
the component's edge set. We reverse the prefix with the largest
positive gain and recompute the gains. Refinement stops when no
prefix improves the cut or ten reversals have been accepted in the
component.

\FloatBarrier

\subsection{Chromosome-22 phasing performance}
\label{sec:haplotype_results}

We use the computational environment described in
Section~\ref{sec:experimental_setup} and evaluate the output
haplotypes against the HG002 T2TQ100 truth set. The QHap evaluator
counts mismatched sites for the Hamming error rate (HE) and
contiguous runs of disagreement for its switch error rate (SE).
Within each phase set, it compares both haplotype orientations
and takes the lower count separately for each metric. It sums
these counts over the eight phase sets before computing the
rates in Table~\ref{tab:haplotype_application}. Component-level
results are provided in Supplementary Section~S3.

\begin{table}[!htb]
 \centering
 \small
 \caption{Phasing accuracy and runtime of SNP-based QHap-fast workflows.
 On HG002 chromosome~22, each production solve uses 128 trajectories and runs for
 500 iterations on components with fewer than 5000 vertices or 1000 iterations otherwise.
 In the single-pass workflow, each bSB step-size trial also uses 128 trajectories.
 HE and SE are computed from the counts of mismatched SNP sites
 and contiguous runs of disagreement, respectively, after
 orientation adjustment by the QHap evaluator. Their denominators
 are 28,656 and 28,655, respectively.
 A dash indicates that genomic-prefix refinement was not used.
 $T_{\mathrm{solve}}$ includes parameter preparation, initialization,
 GPU evolution and candidate selection;
 $T_{\mathrm{refine}}$ measures the time spent on genomic-prefix refinement.
 $T_{\mathrm{total}}$ is the sum of fragment-extraction and complete
 phasing times, including graph construction, solving,
 postprocessing and VCF writing.
 Evaluation is timed separately.
 Times are means of two executions per method.}
 \label{tab:haplotype_application}

 \renewcommand{\arraystretch}{1.15}
 \setlength{\tabcolsep}{5pt}

 \begin{tabular*}{\linewidth}
 {@{\extracolsep{\fill}}lrrrrr@{}}
 \toprule
 Solver & HE (\%) & SE (\%) &
 $T_{\mathrm{solve}}$ (s) &
 $T_{\mathrm{refine}}$ (s) &
 $T_{\mathrm{total}}$ (s) \\
 \midrule
 \multicolumn{6}{l}
 {\textbf{(a) Original iterative SNP-based QHap-fast workflow}} \\
 \addlinespace[3pt]
 bSB   & 24.5952 & 0.017449 & 48.656 & --- & 147.263 \\
 PLbSB &  7.2480 & 0.010469 & 32.279 & --- & 130.891 \\
 \addlinespace[6pt]
 \multicolumn{6}{l}
 {\textbf{(b) Single-pass SNP-based QHap-fast workflow}} \\
 \addlinespace[3pt]
 bSB   & 27.4567 & 0.097714 & 16.524 & 0.715 & 102.722 \\
 PLbSB &  0      & 0        & 11.712 & 0.622 &  98.607 \\
 \bottomrule
 \end{tabular*}
\end{table}

In the original iterative workflow, replacing bSB coupling with PLbSB coupling
reduces the number of mismatched sites from 7,048 to 2,077 and
the number of disagreement runs from five to three. HE falls
from $24.60\%$ to $7.25\%$, a $70.53\%$ reduction relative to bSB.
For both methods, all errors occur in the 16,047-site component.
The workflow makes 23 solver calls with bSB and 20 with PLbSB.
The corresponding end-to-end times are 147.26 and 130.89~s.

Before prefix refinement in the single-pass workflow, the haplotypes
inferred from PLbSB partitions contain 5,814 mismatched sites and seven
disagreement runs. The corresponding bSB counts are 10,530 and 43.
After refinement, the bSB haplotypes retain 7,868 mismatched sites and 28 disagreement runs. For
PLbSB, 12 prefix reversals across three components reduce both counts to
zero in the blockwise evaluation of 28,656 SNPs.

The single-pass workflow with PLbSB takes 11.71~s for solving and 0.62~s for
prefix refinement, with an end-to-end runtime of 98.61~s. This is $4.0\%$
lower than the 102.72~s for the corresponding bSB workflow and $24.7\%$
lower than the 130.89~s for the original iterative workflow with PLbSB
coupling.

Replacing bSB coupling with PLbSB coupling improves phasing accuracy in the
original iterative workflow. Before refinement in the single-pass workflow,
the haplotypes inferred from PLbSB partitions contain fewer mismatched
sites and disagreement runs than their bSB counterparts. From the PLbSB
partitions, prefix reversals selected by cut gain recover the relative
phase within each evaluated block.

\section{Conclusion} In SB, the dynamics of coupled oscillators guide the
search for low-energy spin configurations. To compute the coupling field,
bSB uses the current positions and dSB uses their signs. We proposed a novel algorithm, phase-leading SB, that incorporates momentum by predicting the positions used to evaluate the field. With
inactive predictor bounds, PLbSB introduces mode-dependent velocity
feedback. In PLdSB, the predicted sign can reverse an oscillator's
contribution to neighboring fields while its actual sign is unchanged.
Because the predicted and actual positions coincide at rest, each variant
preserves the fully saturated resting configurations of its baseline at the
final pump value $p=1$.

Ablations show that phase-leading coupling improves mean solution quality
in both families. The endogenous rules adapt the coupling scale, lead times
and integration steps to each instance to support robust use of this
coupling across graph structures. PLbSB reaches the best-known value on
more instances than either ballistic baseline. PLdSB has lower estimated
time to solution than dSB on 30 of the 31 instances. On HG002
chromosome~22, replacing bSB coupling with PLbSB coupling improves phasing
accuracy in the original iterative QHap-fast workflow. With the same
prefix refinement, the single-pass workflow with PLbSB yields Hamming and switch error rates
of zero in QHap's blockwise evaluation and takes less
time end to end than its bSB counterpart.

Further theoretical investigations could establish a closer connection between the local feedback mechanisms and final-solution distributions by examining their interaction with nonlinear saturation and wall impacts. Another direction is to investigate whether information from past trajectories can complement phase-leading prediction, thereby extending our understanding of how temporal information guides collective search in quantum-inspired Ising solvers.

\section*{Acknowledgements}
This study is supported by the Shenzhen International Quantum Academy (Grant No. SIQA2025KFKT06), the CPS Yangtze Delta Region Industrial Innovation Center of Quantum and Information Technology–MindSpore Quantum Open Fund, and the Shenzhen Science and Technology Program (Grant No. SYSPG20241211173852024).
\section*{Code and data availability}
    The source code and data required to reproduce the numerical results
    reported in this paper are publicly available at
    \url{https://github.com/Zr1311/PLSB}.
\section*{Supporting information}
Supplementary Sections S1--S3 provide the parameter rules, complete benchmark results with TTS, TTT and solver configurations, and implementation settings and component-level results for the two haplotype-phasing comparisons.
\begingroup
\raggedbottom
\interlinepenalty=10000
\bibliography{sample}
\endgroup
\end{document}


\raggedbottom
\maketitle
\thispagestyle{empty}

\renewcommand{\thesection}{S\arabic{section}}
\renewcommand{\theequation}{S\arabic{equation}}
\renewcommand{\thetable}{S\arabic{table}}

\section{Endogenous parameter calculation}
\label{sec:endogenous_parameters}

The rules in Section~3.3 of the main text determine the coupling scale,
lead times and integration steps from the coupling matrix and static
field of each instance. Table~\ref{tab:parameters} summarizes the rules
for both variants. The coupling gains and lead ranges are chosen
heuristically. The integration steps also use a bound on the force and,
for PLbSB, the negative-mode condition derived in Section~3.2 of the
main text.

\subsection{Interaction and field statistics}
\label{sec:parameter_scales}

Consider an instance with $N\geq2$ spins, a nonzero real symmetric
coupling matrix $J$ with zero diagonal, and a static field $\boldsymbol h$.
Write $\lambda_-=\lambda_{\min}(J)$ for the smallest eigenvalue.
Since $J$ is symmetric, its spectral radius
$\rho=\max\{\lambda_{\max}(J),-\lambda_-\}$ equals $\|J\|_2$, the operator norm
induced by the Euclidean norm. Hence
$\|J\boldsymbol u\|_2\leq\rho\|\boldsymbol u\|_2$~\cite{HornJohnson2012}.
For coupling inputs with $|u_j|\leq1$, the row strength
$r_i=\sum_j|J_{ij}|$ bounds the local interaction $|(J\boldsymbol u)_i|$.
Write $r_{\max}=\max_i r_i$. The squared Frobenius norm of $J$ is
$F=\sum_{i,j}J_{ij}^2$. The squared Euclidean norm and largest absolute
entry of the static field are $H=\sum_i h_i^2$ and
$h_\infty=\max_i|h_i|$, respectively.

Let $\mathcal E$ contain the nonzero edges $(i,j)$ with $i<j$, so
the graph density is $\delta=2|\mathcal E|/[N(N-1)]$. The $N$ row
strengths have mean $\bar r=N^{-1}\sum_i r_i$, and the nonzero edge
magnitudes have mean $\mu_w=|\mathcal E|^{-1}\sum_{(i,j)\in\mathcal E}|J_{ij}|$.
Their coefficients of variation, $v_r$ and $v_w$, are the respective
population standard deviations divided by these means.

For a vector $\boldsymbol z$ of independent standard Gaussian entries,
each $(J\boldsymbol z)_i$ is centered Gaussian with mean absolute value
$\sqrt{2/\pi}$ times its standard deviation~\cite{Leone1961}.
We define $\beta$ as the ratio of the expected total absolute
interaction under this probe to the sum of the absolute coupling weights,
\begin{equation}
 \beta=\frac{\mathbb E\|J\boldsymbol z\|_1}{\sum_{i,j}|J_{ij}|}
      =\sqrt{\frac{2}{\pi}}\,
       \frac{\sum_i\sqrt{\sum_jJ_{ij}^2}}{\sum_{i,j}|J_{ij}|}.
\label{eq:s-gaussian_balance}
\end{equation}
At the same total absolute weight, a smaller $\beta$ indicates stronger
cancellation under the Gaussian probe. PLbSB uses the
weight $\chi=(\beta+v_w^2)/(1+v_w^2)$ to interpolate between the
spectral radius and the largest row strength, defining a dimensionless
factor $R$ by
\begin{equation}
 \rho R=(1-\chi)\rho+\chi r_{\max}.
\label{eq:s-row_factor}
\end{equation}
Thus $\rho\leq\rho R\leq r_{\max}$. For equal edge magnitudes, $v_w=0$ and
$\chi=\beta$. At fixed $\beta$, increasing $v_w$ moves $\chi$ toward
one and $\rho R$ toward the row bound.

\subsection{Coupling scale and lead-time portfolio}
\label{sec:parameter_coupling}
\label{sec:parameter_leads}

PLbSB takes $\nu=\max\{\rho,\sqrt{H/N}\}$ as the larger of the
spectral radius and the root-mean-square field. It sets the coupling
scale to $\xi_{\mathrm b}=G/\nu$ with gain
\begin{equation}
 G=\sqrt{1+\left(\frac{\rho}{\nu}\right)^2
 (1-\delta)\left[R+(\chi v_r)^2\right]}.
\label{eq:s-ballistic_coupling}
\end{equation}
In this gain, $1-\delta$ weights the correction for sparsity, and
$(\chi v_r)^2$ increases it when row strengths are uneven. The factor
$(\rho/\nu)^2$ reduces the correction when the root-mean-square field
exceeds $\rho$. PLdSB and the
benchmark SB solvers use
\begin{equation}
 \xi_{\mathrm d}=\frac{\sqrt{N-1}}{2\sqrt{F+H/2}}.
\label{eq:s-discrete_coupling}
\end{equation}
In zero field, Eq.~\eqref{eq:s-discrete_coupling} recovers the SB normalization,
for which the interaction $\xi_{\mathrm d}J\boldsymbol s$ has root-mean-square
magnitude $\tfrac12\sqrt{(N-1)/N}$ over coordinates and independent unbiased
spins~\cite{Goto2021}.

Multiplying $J$ and $\boldsymbol h$ by a common factor $a>0$ divides
each endogenous coupling scale by $a$. This preserves $\xi J$,
$\xi\boldsymbol h$ and the dimensionless graph statistics, so the lead
times and integration steps are independent of the units of the objective.

Table~\ref{tab:parameters} gives the upper endpoint $\tau_{\max}$
and span $S$ of the positive-lead interval $[\tau_{\max}/S,\tau_{\max}]$.
The ballistic endpoint decreases with the interaction scale
$\xi_{\mathrm b}\rho R$ from Eq.~\eqref{eq:s-row_factor}. The discrete
rule also includes the static field, which can drive a coordinate across
zero. In the ballistic span, $n_{\mathrm{eff}}=(\sum_i r_i)/r_{\max}$
and $P=F/r_{\max}^2$ account for the distribution of interaction
strength across the graph. On an equal-weight $k$-regular graph with $k\geq1$,
$n_{\mathrm{eff}}=N$ and $P=N/k$, giving $S=N-k$. The discrete rule uses $S=N$ and includes leads down
to $\tau_{\max}/N$.

For a batch of $B>1$ trajectories, the solver assigns
$M=\min\{B,1+\lceil\log_2 B\rceil\}$ lead groups. When $M>2$, one
group has zero lead and the positive leads are geometrically spaced,
\begin{equation}
 \widehat\tau_m=
 \begin{cases}
  0, & m=0,\\
  \tau_{\max}S^{(m-1)/(M-2)-1}, & 1\leq m<M.
 \end{cases}
\label{eq:s-lead_groups}
\end{equation}
Trajectory $b=0,\ldots,B-1$ receives $\tau_b=\widehat\tau_{\lfloor bM/B\rfloor}$.
The benchmark batch of 128 therefore assigns 16 trajectories to each
of eight groups and returns the configuration with the lowest final Ising energy. For $M=2$, the
two leads are $0$ and $\tau_{\max}$. A single trajectory uses
$\tau_{\max}$. All positive leads coincide when $S=1$.

\subsection{Integration steps}
\label{sec:parameter_steps}

Let $\boldsymbol f=-(1-p)\boldsymbol x+\xi(J\boldsymbol u+\boldsymbol h)$,
where $\boldsymbol u$ is the bounded predictor for PLbSB or its sign
for PLdSB. Here $p\in[0,1]$ is the pump value and $\xi$ is the
coupling scale of the chosen variant. Since $\|\boldsymbol x\|_2$
and $\|\boldsymbol u\|_2$ are at most $\sqrt N$, the root-mean-square
force satisfies $\|\boldsymbol f\|_2/\sqrt N\leq1+\xi(\rho+h_\infty)$.
In the momentum-first update, the force contributes
$\Delta t^2\boldsymbol f$ to the displacement. Using the force bound to keep the
root-mean-square magnitude of this contribution within the wall
separation of two gives the step limit
\begin{equation}
 \Delta t_{\mathrm{spec}}=\sqrt{\frac{2}{1+\xi(\rho+h_\infty)}}.
\label{eq:s-force_cap}
\end{equation}
To account for the largest interaction on a single coordinate,
PLbSB uses $r_{\max}$ to set a second limit,
$\Delta t_{\mathrm{row}}=2/\sqrt{1+\xi r_{\max}}$.

The negative-mode condition in Section~3.2 of the main text follows
from the unit-disk stability criterion~\cite{Jury1962}. For a fixed pump, the condition applies while the predictor is
unsaturated and no wall is hit. PLbSB bounds the feedback at the largest
assigned lead $\tau_*=\max_b\tau_b$.
Set $\kappa=\xi|\lambda_-|$ and $\gamma=\kappa\tau_*$.
Writing $t$ for a trial step size, the feedback limit is the positive
root of $(2+\kappa)t^2+2\gamma t=4$,
\begin{equation}
 \Delta t_{\mathrm{fb}}
 =\frac{4}{\sqrt{\gamma^2+4(2+\kappa)}+\gamma}.
\label{eq:s-feedback_cap}
\end{equation}
Over the pump schedule, the stiffness of each negative-eigenvalue mode
is at most $1+\kappa$. At the chosen root,
$(1+\kappa)t^2+2\gamma t=4-t^2<4$, which gives a strict margin in
the interior stability condition for positive leads.
PLbSB takes the smallest of the three step limits.
PLdSB caps the spectral step in Eq.~\eqref{eq:s-force_cap} at one.

\begin{table}[htbp]
\centering
\caption{Endogenous parameter rules for PLSB. PLbSB and PLdSB calculate
their parameters from the input instance before evolution. The
trajectory-specific integration steps for PLbSB are given in
Eq.~(\ref{eq:s-step_dispersion}).}
\label{tab:parameters}
\small
\renewcommand{\arraystretch}{1.5}
\setlength{\tabcolsep}{7pt}
\begin{tabular}{@{}lll@{}}
\toprule
Quantity & PLbSB & PLdSB\\
\midrule
Coupling scale $\xi$ & $G/\nu$ & $\dfrac{\sqrt{N-1}}{2\sqrt{F+H/2}}$\\
Lead endpoint $\tau_{\max}$ & $2/\sqrt{1+\xi\rho R}$ & $2/\sqrt{1+\xi(\rho+2h_\infty)}$\\
Lead span $S$ & $1+(n_{\mathrm{eff}}-1)\max\{0,1-N/[(N-1)P]\}$ & $N$\\
Base step $\Delta t_{\mathrm{base}}$ & $\min\{\Delta t_{\mathrm{spec}},\Delta t_{\mathrm{row}},\Delta t_{\mathrm{fb}}\}$ & $\min\{1,\Delta t_{\mathrm{spec}}\}$\\
\bottomrule
\end{tabular}
\end{table}

\subsection{Batch assignment and implementation}
\label{sec:parameter_implementation}

For $B>1$, PLbSB introduces a bounded spread of steps when row strengths differ.
For the $K$ pump values $p_k$ defined in Section~2 of the main text,
the estimated phase of the
uncoupled oscillator is $\Phi=\Delta t_{\mathrm{base}}
\sum_{k=0}^{K-1}\sqrt{1-p_k}$. With $c_r=v_r^2/(1+v_r^2)$,
trajectory $b$ uses the step
\begin{equation}
 \Delta t_b=\Delta t_{\mathrm{base}}
 \left(1-c_r u_b\frac{2\pi}{\Phi+2\pi}\right),
\label{eq:s-step_dispersion}
\end{equation}
where $u_b$ is the fractional part of $b(\sqrt5-1)/2$. The sequence $\{u_b\}$ samples
$[0,1)$ by an irrational rotation~\cite{Weyl1916}. The spread
varies the estimated phase of the
uncoupled oscillator across trajectories while keeping
$0<\Delta t_b\leq\Delta t_{\mathrm{base}}$. It vanishes for equal
row strengths. PLdSB uses $\Delta t_b=\Delta t_{\mathrm{base}}$ for every trajectory. All assigned leads and
steps remain fixed during evolution.

The implementation divides $J$ and $\boldsymbol h$ by their largest
absolute coefficient before computing the instance statistics, then
converts $\xi$ back to the original units. It obtains the extremal
eigenvalues by dense symmetric eigendecomposition for $N\leq256$.
For larger instances it uses ARPACK to compute the smallest and
largest eigenvalues separately~\cite{Lehoucq1998ARPACK}.

A user-specified coupling scale or lead time replaces the corresponding
automatic value. A specified lead still enters the ballistic feedback
limit. Specifying an integration step overrides the automatic step and
disables step dispersion. In the lead-time sweep in Section~4.5 of the
main text, each trajectory retains the actual step $\Delta t_b$ of its
zero-lead control throughout the sweep.

\section{Benchmark data and solver configurations}
\subsection{Target definitions and timing}
The full benchmark comprises 132 instances, including the 31 in
Table~1 of the main text. We use published best-known cut values for
the 71 Gset Max-Cut
instances~\cite{GsetArchive,Ma2017MaxKCut,Goudet2024LPI,Khan2025G63,Zick2026Cosm}.
For the 60 Beasley QUBO instances from OR-Library, we multiply both
the maximization objective and its published best-known value by $-1$
to obtain the minimization form~\cite{BeasleyBQPData,Beasley1998BQP,Merz2000BQP}.
The K2000 target is the best-known cut reported by Goto et al.~\cite{Goto2021}.

Table~\ref{tab:full_performance} reports time to solution (TTS) for the
best-known objective value of each instance.
Table~\ref{tab:full_target} reports time to target (TTT) at a relative
gap of at most $1\%$. Let $C$ and $F_Q$ denote the cut value and the
QUBO objective returned by a run, respectively. Relative to the
corresponding best-known values, the gaps are
$(C_{\mathrm{best}}-C)/|C_{\mathrm{best}}|$ for Max-Cut and
$(F_Q-F_{Q,\mathrm{best}})/|F_{Q,\mathrm{best}}|$ for QUBO minimization.

Each of the 100 independent runs returns the best of 128 final
configurations. For each target, we use the observed fraction of runs
that reach it and the mean time per complete solver call to estimate the
time required for a $99\%$ probability of at least one successful run,
as in Section~4.2 of the main text~\cite{Ronnow2014,Hamerly2019,Tao2026}.
A hit is assessed at final readout for both measures. With 100 hits, the
estimate equals the mean runtime. With zero hits, we report $>L$, where
$L$ is the empirical threshold obtained by substituting a hit rate of
$1/100$ in the same formula. This threshold has no associated confidence level.

\subsection{Execution stages and parameter records}
Table~\ref{tab:shared_configuration} lists the stages of each solver.
SB uses the same five candidate step sizes as the original bSB and dSB experiments~\cite{Goto2021}.
Each trial uses $\xi_{\mathrm{SB}}=\xi_{\mathrm d}$ from
Eq.~\eqref{eq:s-discrete_coupling}.
Both SB and TESB select the candidate with the best trial objective
and use the mean objective to break ties. SB uses 128 trajectories per
trial in the benchmark and 100 in the component ablation, with 128 in
production for both.

TESB forms its tabu pool from the final configurations of the warm-up
trajectories~\cite{Tao2026}. We use a warm-up coupling scale of
$1/q$, where $q=\max_i|\sum_j J_{ij}|$. This normalization requires
$q>0$ and uses the signed row sums. Each trajectory whose final objective value
is worse than the best in the batch contributes one entry to the pool.
When at least two trajectories qualify, each tabu-guided update in the
coupling-scale trials and the production run draws two entries with replacement.
Otherwise the tabu term is zero. After the trials, TESB reinitializes the
trajectories for the production run at the selected coupling scale.

Tables~\ref{tab:sb_parameters} and~\ref{tab:tesb_parameters} give
the parameter choices observed over the 100 runs of each instance.
PLSB uses the same calculated parameters in every run of a given
instance and variant, including the lead-time portfolio in
Section~\ref{sec:parameter_coupling}.

\begin{table}[!htbp]
\centering
\caption{Execution stages and numerical settings of the benchmark solvers.
The SB row applies to both bSB and dSB. Batch sizes count parallel trajectories. The preliminary stages in
panel (a) contribute to the reported runtimes. For PLSB, this stage
consists of parameter calculation. In panel (b), $\mathcal U(a,b)$ denotes the uniform distribution
on $(a,b)$.}
\label{tab:shared_configuration}
\begingroup
\fontsize{9pt}{11pt}\selectfont
\renewcommand{\arraystretch}{1.25}
\setlength{\tabcolsep}{6pt}
\begin{tabular}{@{}llrrr@{}}
\toprule
\multicolumn{5}{l}{\textbf{(a) Execution stages}}\\
Method & Preliminary stage & \shortstack{Trial/warm-up\\batch size} &
\shortstack{Production\\iterations} & \shortstack{Production\\batch size}\\
\midrule
SB & $5\times1000$ (step trials) & 128 & 10,000 & 128\\
TESB & $1000$ warm-up $+\ 4\times1000$ trials & 128 & 9000 & 128\\
PLSB & Parameter calculation & -- & 10,000 & 128\\
\bottomrule
\end{tabular}

\medskip
\begin{tabular}{@{}llll@{}}
\toprule
\multicolumn{4}{l}{\textbf{(b) Numerical settings}}\\
Method & Initial $x_i,y_i$ & Coupling scale $\xi$ & Integration step $\Delta t$\\
\midrule
SB & $\mathcal U(-0.01,0.01)$ & $\xi_{\mathrm{SB}}$ & $\{0.25,0.5,0.75,1,1.25\}$\\
TESB & $\mathcal U(-0.005,0.005)$ & $\{0.02,0.05,0.08,0.1\}$ & $1$\\
PLSB & $\mathcal U(-0.01,0.01)$ & Section~S1 & Section~S1\\
\bottomrule
\end{tabular}
\endgroup
\end{table}
\FloatBarrier

\subsection{Results on the full benchmark}
\label{sec:full_benchmark_results}

In Table~\ref{tab:full_performance}, PLbSB reaches the best-known
objective value at least once on 82 instances, compared with 22 for bSB
and 44 for TEbSB. The largest difference in coverage occurs on the
Beasley instances. PLbSB, bSB and TEbSB reach the target on 59, 19
and 24 of the 60 instances, respectively. On Gset, the corresponding
counts are 22, 3 and 20 out of 71. We compare TTS on
instances where both methods attain the best-known value. PLbSB has lower TTS
on all 22 instances shared with bSB and on 39 of the 40 shared with
TEbSB. The median baseline-to-PLbSB TTS ratios are 1.84 and 1.83,
respectively.

dSB, TEdSB and PLdSB record at least one hit on 102, 87 and 103
instances, respectively. Among instances where both solvers record a
hit, PLdSB has lower TTS on 97 of 102 compared with dSB and on 85 of
86 compared with TEdSB. Across these two sets of instances, the median
ratios of baseline TTS to PLdSB TTS, calculated before rounding, are
1.87 for dSB and 5.55 for TEdSB.

At the $1\%$ gap threshold in Table~\ref{tab:full_target}, PLbSB,
bSB and TEbSB record hits on 129, 106 and 124 instances, respectively.
Both dSB and PLdSB meet this threshold in all 100 runs on every
instance. Their TTT therefore equals the mean batch runtime. PLdSB
has lower TTT on all 132 instances, with a median dSB-to-PLdSB ratio
of 1.77.

\begingroup
\setlength{\tabcolsep}{2.9pt}
\renewcommand{\arraystretch}{1.10}
\fontsize{9pt}{11pt}\selectfont
\begin{longtable}{@{}lrr*{6}{r}@{}}
\caption{Time to solution for the Max-Cut and QUBO benchmark set.
For each of the 132 instances, entries give
$\mathrm{TTS}_{99}$ in seconds, with the number of runs attaining the
best-known value out of 100 independent runs in parentheses. Zero-hit
entries follow the empirical $>L$ convention in Section~S2.1.}\label{tab:full_performance}\\
\toprule
Instance & $N$ & Best-known value & \multicolumn{3}{c}{Ballistic variants} & \multicolumn{3}{c}{Discrete variants} \\
\cmidrule(lr){4-6}\cmidrule(lr){7-9}
 & & & bSB & TEbSB & PLbSB & dSB & TEdSB & PLdSB \\
\midrule
\endfirsthead
\multicolumn{9}{l}{\tablename\ \thetable\ (continued)}\\
\multicolumn{9}{l}{\textit{$\mathrm{TTS}_{99}$ (s); parentheses give the number of hits on the best-known value in 100 runs.}}\\
\toprule
Instance & $N$ & Best-known value & \multicolumn{3}{c}{Ballistic variants} & \multicolumn{3}{c}{Discrete variants} \\
\cmidrule(lr){4-6}\cmidrule(lr){7-9}
 & & & bSB & TEbSB & PLbSB & dSB & TEdSB & PLdSB \\
\midrule
\endhead
\midrule
\multicolumn{9}{r}{Continued on next page}\\
\endfoot
\bottomrule
\endlastfoot
\multicolumn{9}{l}{\textit{Gset}}\\*
G1 & 800 & $11624$ & $>649.5$ (0) & $5.303$ (82) & $1.397$ (92) & $1.433$ (100) & $2.603$ (97) & $0.739$ (100) \\
G2 & 800 & $11620$ & $>649.5$ (0) & $>905.3$ (0) & $16.72$ (19) & $4.104$ (80) & $17.32$ (41) & $1.344$ (92) \\
G3 & 800 & $11622$ & $>648.3$ (0) & $19.55$ (38) & $0.7597$ (99) & $1.435$ (100) & $4.554$ (87) & $0.7366$ (100) \\
G4 & 800 & $11646$ & $>649.5$ (0) & $28.98$ (28) & $3.08$ (68) & $1.44$ (100) & $3.309$ (94) & $0.7358$ (100) \\
G5 & 800 & $11631$ & $>649.3$ (0) & $89.95$ (10) & $0.7626$ (100) & $1.433$ (100) & $5.627$ (80) & $0.7363$ (100) \\
G6 & 800 & $2178$ & $>649.6$ (0) & $>914.2$ (0) & $0.99$ (97) & $1.432$ (100) & $3.4$ (93) & $0.7442$ (100) \\
G7 & 800 & $2006$ & $>670.4$ (0) & $175.6$ (5) & $0.7516$ (100) & $1.491$ (100) & $3.22$ (94) & $0.7414$ (100) \\
G8 & 800 & $2005$ & $>648.9$ (0) & $458.8$ (2) & $0.751$ (100) & $1.49$ (100) & $5.403$ (82) & $0.7431$ (100) \\
G9 & 800 & $2054$ & $>674.8$ (0) & $458.1$ (2) & $>344.7$ (0) & $1.437$ (100) & $5.276$ (82) & $0.7444$ (100) \\
G10 & 800 & $2000$ & $>671.2$ (0) & $>895.5$ (0) & $29.8$ (11) & $8.277$ (55) & $21.59$ (35) & $3.013$ (68) \\
G11 & 800 & $564$ & $>488.3$ (0) & $>795.8$ (0) & $8.061$ (26) & $1.089$ (100) & $19.27$ (35) & $0.549$ (100) \\
G12 & 800 & $556$ & $>490.3$ (0) & $395.7$ (2) & $2.738$ (59) & $1.094$ (100) & $35.31$ (21) & $0.5504$ (100) \\
G13 & 800 & $582$ & $>493.7$ (0) & $796.9$ (1) & $5.174$ (38) & $1.105$ (99) & $70.85$ (11) & $0.556$ (99) \\
G14 & 800 & $3064$ & $>506.5$ (0) & $>810.8$ (0) & $>261.2$ (0) & $>518.7$ (0) & $>844.6$ (0) & $>258.9$ (0) \\
G15 & 800 & $3050$ & $>505.8$ (0) & $>841.7$ (0) & $>261.3$ (0) & $11.68$ (37) & $266.6$ (3) & $9.032$ (25) \\
G16 & 800 & $3052$ & $>504.5$ (0) & $>798.5$ (0) & $>260.9$ (0) & $18.87$ (24) & $134.9$ (6) & $8.641$ (26) \\
G17 & 800 & $3047$ & $>501.1$ (0) & $>796.4$ (0) & $>260.7$ (0) & $83.35$ (6) & $825.9$ (1) & $85.31$ (3) \\
G18 & 800 & $992$ & $>527.7$ (0) & $>797.6$ (0) & $>259.9$ (0) & $29.66$ (16) & $47.88$ (16) & $8.219$ (27) \\
G19 & 800 & $906$ & $>498.9$ (0) & $>484.2$ (0) & $86.02$ (3) & $1.117$ (100) & $8.2$ (63) & $0.5617$ (100) \\
G20 & 800 & $941$ & $>505$ (0) & $58.63$ (13) & $0.6696$ (98) & $1.323$ (98) & $5.927$ (75) & $1.077$ (91) \\
G21 & 800 & $931$ & $>506.2$ (0) & $>794.2$ (0) & $>259.9$ (0) & $71.22$ (7) & $53.29$ (14) & $35.63$ (7) \\
G22 & 2000 & $13359$ & $>952.8$ (0) & $>1052$ (0) & $>582.9$ (0) & $22.97$ (36) & $152.2$ (7) & $12.29$ (37) \\
G23 & 2000 & $13344$ & $>925.5$ (0) & $>1055$ (0) & $>585$ (0) & $5.874$ (82) & $130.8$ (8) & $1.769$ (96) \\
G24 & 2000 & $13337$ & $>973.2$ (0) & $1029$ (1) & $>585.3$ (0) & $29.8$ (28) & $153.9$ (7) & $9.228$ (46) \\
G25 & 2000 & $13340$ & $>953.5$ (0) & $>1027$ (0) & $>585.8$ (0) & $118$ (8) & $1084$ (1) & $54.05$ (10) \\
G26 & 2000 & $13328$ & $>923.3$ (0) & $>1027$ (0) & $>584.7$ (0) & $22.29$ (37) & $115.8$ (9) & $9.527$ (45) \\
G27 & 2000 & $3341$ & $>995.5$ (0) & $347.8$ (3) & $290.5$ (2) & $2.231$ (100) & $28.39$ (32) & $1.246$ (99) \\
G28 & 2000 & $3298$ & $>949.4$ (0) & $>1030$ (0) & $50.43$ (11) & $2.792$ (97) & $33.9$ (27) & $1.788$ (96) \\
G29 & 2000 & $3405$ & $>977.1$ (0) & $>1031$ (0) & $>583.7$ (0) & $9.339$ (66) & $105.7$ (10) & $6.116$ (61) \\
G30 & 2000 & $3413$ & $>929.5$ (0) & $>1034$ (0) & $>582.3$ (0) & $19.06$ (41) & $173.1$ (6) & $15.5$ (31) \\
G31 & 2000 & $3310$ & $>925.8$ (0) & $>1028$ (0) & $>582.4$ (0) & $49.39$ (18) & $>1066$ (0) & $23.09$ (22) \\
G32 & 2000 & $1410$ & $>749.3$ (0) & $>868.1$ (0) & $>461.6$ (0) & $>810.6$ (0) & $>897.7$ (0) & $>475.1$ (0) \\
G33 & 2000 & $1382$ & $>767$ (0) & $>859.1$ (0) & $>468$ (0) & $>803.8$ (0) & $>899.2$ (0) & $>483.1$ (0) \\
G34 & 2000 & $1384$ & $>748.1$ (0) & $>865.8$ (0) & $>457.4$ (0) & $158.4$ (5) & $>896.1$ (0) & $234.6$ (2) \\
G35 & 2000 & $7687$ & $>804.4$ (0) & $>930.8$ (0) & $>520.7$ (0) & $>858$ (0) & $>967.6$ (0) & $>503.3$ (0) \\
G36 & 2000 & $7680$ & $>802.1$ (0) & $>932.1$ (0) & $>519.4$ (0) & $>858.2$ (0) & $>948.8$ (0) & $>501.7$ (0) \\
G37 & 2000 & $7691$ & $>806.5$ (0) & $>907.6$ (0) & $>520$ (0) & $>858.8$ (0) & $>948.1$ (0) & $>503$ (0) \\
G38 & 2000 & $7688$ & $>801.9$ (0) & $>905.6$ (0) & $>519.3$ (0) & $>857.1$ (0) & $>951.7$ (0) & $>502.3$ (0) \\
G39 & 2000 & $2408$ & $>800.2$ (0) & $>900.8$ (0) & $>517.9$ (0) & $>853.7$ (0) & $959.9$ (1) & $>502.9$ (0) \\
G40 & 2000 & $2400$ & $>803.7$ (0) & $>924.2$ (0) & $>516.8$ (0) & $>881.5$ (0) & $>947.3$ (0) & $>500.9$ (0) \\
G41 & 2000 & $2405$ & $>828.1$ (0) & $>906.9$ (0) & $>517.8$ (0) & $>854.2$ (0) & $>970.4$ (0) & $502.8$ (1) \\
G42 & 2000 & $2481$ & $>806.9$ (0) & $>904.1$ (0) & $>518.7$ (0) & $>862.3$ (0) & $>941$ (0) & $>503$ (0) \\
G43 & 1000 & $6660$ & $>573.1$ (0) & $25.59$ (28) & $0.8742$ (97) & $1.221$ (100) & $9.986$ (56) & $0.6506$ (100) \\
G44 & 1000 & $6650$ & $>547.3$ (0) & $39.8$ (19) & $3.011$ (64) & $1.22$ (100) & $3.66$ (90) & $0.6527$ (100) \\
G45 & 1000 & $6654$ & $>571.7$ (0) & $88.51$ (9) & $>305.5$ (0) & $1.437$ (98) & $18.28$ (36) & $0.8528$ (97) \\
G46 & 1000 & $6649$ & $>568$ (0) & $79.41$ (10) & $5.445$ (43) & $1.267$ (99) & $10.55$ (54) & $0.6518$ (100) \\
G47 & 1000 & $6657$ & $>547.1$ (0) & $830.3$ (1) & $>305.8$ (0) & $2.001$ (94) & $35.87$ (21) & $0.8542$ (97) \\
G48 & 3000 & $6000$ & $2.357$ (100) & $42.28$ (24) & $1.577$ (100) & $2.516$ (100) & $10.38$ (70) & $1.632$ (100) \\
G49 & 3000 & $6000$ & $2.358$ (100) & $39.87$ (26) & $1.584$ (100) & $2.512$ (100) & $17.8$ (52) & $1.64$ (100) \\
G50 & 3000 & $5880$ & $2.361$ (100) & $1161$ (1) & $1.585$ (100) & $2.505$ (100) & $7.81$ (80) & $1.638$ (100) \\
G51 & 1000 & $3848$ & $>526.7$ (0) & $>825.7$ (0) & $>285.6$ (0) & $539$ (1) & $813.5$ (1) & $280.9$ (1) \\
G52 & 1000 & $3851$ & $>528.6$ (0) & $>851.7$ (0) & $>284.6$ (0) & $268.5$ (2) & $>809.7$ (0) & $280$ (1) \\
G53 & 1000 & $3850$ & $>524.3$ (0) & $>809.1$ (0) & $>285.3$ (0) & $>538.4$ (0) & $>817.2$ (0) & $>280.1$ (0) \\
G54 & 1000 & $3852$ & $>526.2$ (0) & $>805.5$ (0) & $>286$ (0) & $>537.7$ (0) & $>808$ (0) & $>280.9$ (0) \\
G55 & 5000 & $10299$ & $>2014$ (0) & $>2047$ (0) & $>1512$ (0) & $>2168$ (0) & $>2212$ (0) & $>1489$ (0) \\
G56 & 5000 & $4017$ & $>2012$ (0) & $>2070$ (0) & $>1519$ (0) & $>2170$ (0) & $>2236$ (0) & $>1497$ (0) \\
G57 & 5000 & $3494$ & $>2032$ (0) & $>2045$ (0) & $>1449$ (0) & $>2189$ (0) & $>2299$ (0) & $>1501$ (0) \\
G58 & 5000 & $19294$ & $>2178$ (0) & $>2250$ (0) & $>1598$ (0) & $>2385$ (0) & $>2396$ (0) & $>1566$ (0) \\
G59 & 5000 & $6088$ & $>2225$ (0) & $>2258$ (0) & $>1596$ (0) & $>2362$ (0) & $>2368$ (0) & $>1564$ (0) \\
G60 & 7000 & $14190$ & $>3360$ (0) & $>3415$ (0) & $>2530$ (0) & $>3608$ (0) & $>3600$ (0) & $>2634$ (0) \\
G61 & 7000 & $5799$ & $>3374$ (0) & $>3404$ (0) & $>2546$ (0) & $>3552$ (0) & $>3616$ (0) & $>2653$ (0) \\
G62 & 7000 & $4872$ & $>3276$ (0) & $>3378$ (0) & $>2535$ (0) & $>3538$ (0) & $>3619$ (0) & $>2650$ (0) \\
G63 & 7000 & $27047$ & $>3385$ (0) & $>3499$ (0) & $>2573$ (0) & $>3631$ (0) & $>3740$ (0) & $>2665$ (0) \\
G64 & 7000 & $8753$ & $>3435$ (0) & $>3502$ (0) & $>2572$ (0) & $>3607$ (0) & $>3708$ (0) & $>2665$ (0) \\
G65 & 8000 & $5562$ & $>3779$ (0) & $>3844$ (0) & $>2956$ (0) & $>4104$ (0) & $>4230$ (0) & $>3117$ (0) \\
G66 & 9000 & $6364$ & $>4339$ (0) & $>4502$ (0) & $>3385$ (0) & $>4646$ (0) & $>4762$ (0) & $>3571$ (0) \\
G67 & 10000 & $6950$ & $>4708$ (0) & $>4853$ (0) & $>3745$ (0) & $>5072$ (0) & $>5130$ (0) & $>3949$ (0) \\
G70 & 10000 & $9595$ & $>4310$ (0) & $>4468$ (0) & $>3490$ (0) & $>4633$ (0) & $>4759$ (0) & $>3689$ (0) \\
G72 & 10000 & $7008$ & $>4708$ (0) & $>4844$ (0) & $>3712$ (0) & $>5011$ (0) & $>5130$ (0) & $>3917$ (0) \\
G77 & 14000 & $9940$ & $>6350$ (0) & $>6530$ (0) & $>5085$ (0) & $>6789$ (0) & $>6928$ (0) & $>5369$ (0) \\
G81 & 20000 & $14060$ & $>8896$ (0) & $>9130$ (0) & $>7195$ (0) & $>9502$ (0) & $>9693$ (0) & $>7604$ (0) \\
\midrule
\multicolumn{9}{l}{\textit{Beasley QUBO}}\\*
bqp50-1 & 50 & $-2098$ & $0.9005$ (100) & $0.8274$ (100) & $0.4895$ (100) & $0.874$ (100) & $0.8539$ (100) & $0.4519$ (100) \\
bqp50-2 & 50 & $-3702$ & $0.8837$ (100) & $0.8221$ (100) & $0.4419$ (100) & $0.8858$ (100) & $1.616$ (100) & $0.4457$ (100) \\
bqp50-3 & 50 & $-4626$ & $0.835$ (100) & $0.8132$ (100) & $0.4436$ (100) & $0.8586$ (100) & $0.8321$ (100) & $0.4489$ (100) \\
bqp50-4 & 50 & $-3544$ & $>379.9$ (0) & $0.8147$ (100) & $0.453$ (100) & $0.8578$ (100) & $1.378$ (100) & $0.4504$ (100) \\
bqp50-5 & 50 & $-4012$ & $0.8277$ (100) & $0.8005$ (100) & $0.4506$ (100) & $0.8549$ (100) & $1.411$ (100) & $0.4536$ (100) \\
bqp50-6 & 50 & $-3693$ & $0.8232$ (100) & $0.7956$ (100) & $0.4434$ (100) & $0.8485$ (100) & $0.8152$ (100) & $0.445$ (100) \\
bqp50-7 & 50 & $-4520$ & $0.8351$ (100) & $>366.3$ (0) & $0.4451$ (100) & $0.8508$ (100) & $0.8238$ (100) & $0.4484$ (100) \\
bqp50-8 & 50 & $-4216$ & $0.8379$ (100) & $0.801$ (100) & $0.4402$ (100) & $0.8529$ (100) & $0.8268$ (100) & $0.4438$ (100) \\
bqp50-9 & 50 & $-3780$ & $>385.1$ (0) & $>370$ (0) & $0.443$ (100) & $0.8604$ (100) & $1.613$ (100) & $0.4451$ (100) \\
bqp50-10 & 50 & $-3507$ & $0.8357$ (100) & $0.8118$ (100) & $0.445$ (100) & $0.8648$ (100) & $1.611$ (100) & $0.4471$ (100) \\
bqp100-1 & 100 & $-7970$ & $>388$ (0) & $>738.2$ (0) & $5.089$ (34) & $0.8738$ (100) & $1.62$ (100) & $0.4605$ (100) \\
bqp100-2 & 100 & $-11036$ & $>390.9$ (0) & $0.8268$ (100) & $0.4603$ (100) & $0.8865$ (100) & $1.602$ (100) & $0.46$ (100) \\
bqp100-3 & 100 & $-12723$ & $0.8618$ (100) & $0.8247$ (100) & $0.4604$ (100) & $0.8716$ (100) & $1.627$ (100) & $0.4661$ (100) \\
bqp100-4 & 100 & $-10368$ & $0.857$ (100) & $0.8377$ (100) & $0.463$ (100) & $1.524$ (93) & $1.621$ (100) & $0.464$ (100) \\
bqp100-5 & 100 & $-9083$ & $>390.2$ (0) & $0.8214$ (100) & $0.4582$ (100) & $0.8782$ (100) & $1.612$ (100) & $0.4608$ (100) \\
bqp100-6 & 100 & $-10210$ & $>393.2$ (0) & $>380.4$ (0) & $0.46$ (100) & $0.877$ (100) & $1.61$ (100) & $0.4632$ (100) \\
bqp100-7 & 100 & $-10125$ & $>390.5$ (0) & $>379.3$ (0) & $211.4$ (1) & $0.8765$ (100) & $1.598$ (100) & $0.4631$ (100) \\
bqp100-8 & 100 & $-11435$ & $0.851$ (100) & $0.8217$ (100) & $0.4598$ (100) & $0.8811$ (100) & $1.61$ (100) & $0.4608$ (100) \\
bqp100-9 & 100 & $-11455$ & $0.8535$ (100) & $0.8241$ (100) & $0.4618$ (100) & $0.8835$ (100) & $1.337$ (100) & $0.4622$ (100) \\
bqp100-10 & 100 & $-12565$ & $>391.3$ (0) & $>377.1$ (0) & $210.1$ (1) & $0.8731$ (100) & $2.503$ (95) & $0.4581$ (100) \\
bqp250-1 & 250 & $-45607$ & $>408.2$ (0) & $2.305$ (96) & $3.749$ (45) & $0.9065$ (100) & $1.624$ (100) & $0.4885$ (100) \\
bqp250-2 & 250 & $-44810$ & $>399.8$ (0) & $1.913$ (87) & $0.4864$ (100) & $0.9009$ (100) & $1.627$ (100) & $0.4874$ (100) \\
bqp250-3 & 250 & $-49037$ & $0.876$ (100) & $0.8489$ (100) & $0.4859$ (100) & $0.9021$ (100) & $1.63$ (100) & $0.4853$ (100) \\
bqp250-4 & 250 & $-41274$ & $>403.8$ (0) & $>387.7$ (0) & $0.4856$ (100) & $0.9043$ (100) & $1.622$ (100) & $0.4866$ (100) \\
bqp250-5 & 250 & $-47961$ & $>402.9$ (0) & $>389.3$ (0) & $0.4892$ (100) & $0.9$ (100) & $1.628$ (99) & $0.4881$ (100) \\
bqp250-6 & 250 & $-41014$ & $0.8813$ (100) & $0.8516$ (100) & $0.4881$ (100) & $0.9149$ (100) & $1.625$ (100) & $0.4896$ (100) \\
bqp250-7 & 250 & $-46757$ & $0.8872$ (100) & $0.8496$ (100) & $0.4874$ (100) & $1.975$ (88) & $1.619$ (100) & $1.817$ (71) \\
bqp250-8 & 250 & $-35726$ & $0.8762$ (100) & $740.3$ (1) & $0.4872$ (100) & $0.9064$ (100) & $1.915$ (98) & $0.4875$ (100) \\
bqp250-9 & 250 & $-48916$ & $>403.8$ (0) & $>388.9$ (0) & $0.4855$ (100) & $0.9121$ (100) & $1.636$ (100) & $0.4865$ (100) \\
bqp250-10 & 250 & $-40442$ & $>402.1$ (0) & $0.8475$ (99) & $0.4877$ (100) & $0.9044$ (100) & $1.634$ (100) & $0.4877$ (100) \\
bqp500-1 & 500 & $-116586$ & $>460.8$ (0) & $>442.7$ (0) & $0.592$ (100) & $1.03$ (100) & $16.47$ (37) & $0.5934$ (100) \\
bqp500-2 & 500 & $-128339$ & $>458.5$ (0) & $10.69$ (34) & $3.911$ (50) & $1.021$ (100) & $1.651$ (99) & $0.59$ (100) \\
bqp500-3 & 500 & $-130812$ & $0.9998$ (100) & $0.9691$ (100) & $0.5877$ (100) & $1.027$ (100) & $1.648$ (100) & $0.5893$ (100) \\
bqp500-4 & 500 & $-130097$ & $>464$ (0) & $>753.7$ (0) & $1.998$ (74) & $1.028$ (100) & $17.19$ (36) & $1.066$ (92) \\
bqp500-5 & 500 & $-125487$ & $>460.6$ (0) & $0.9663$ (100) & $0.5826$ (100) & $1.037$ (100) & $1.665$ (100) & $0.5862$ (100) \\
bqp500-6 & 500 & $-121772$ & $>460.7$ (0) & $>445.9$ (0) & $4.377$ (46) & $1.026$ (100) & $5.065$ (78) & $0.5882$ (100) \\
bqp500-7 & 500 & $-122201$ & $>458.9$ (0) & $>444.6$ (0) & $>269$ (0) & $1.035$ (100) & $11.68$ (48) & $0.5871$ (99) \\
bqp500-8 & 500 & $-123559$ & $>460.4$ (0) & $>443.2$ (0) & $17.88$ (14) & $1.996$ (91) & $54.67$ (13) & $1.018$ (93) \\
bqp500-9 & 500 & $-120798$ & $>459.5$ (0) & $>709.2$ (0) & $1.224$ (89) & $1.035$ (100) & $18.95$ (33) & $0.5901$ (100) \\
bqp500-10 & 500 & $-130619$ & $1.001$ (100) & $>751.5$ (0) & $0.5857$ (100) & $1.353$ (97) & $1.662$ (100) & $0.5911$ (100) \\
bqp1000-1 & 1000 & $-371438$ & $>884.3$ (0) & $>958$ (0) & $1.282$ (99) & $2.024$ (100) & $58.17$ (16) & $1.265$ (100) \\
bqp1000-2 & 1000 & $-354932$ & $1.936$ (100) & $>896.4$ (0) & $1.299$ (100) & $2.01$ (100) & $332.1$ (3) & $1.28$ (100) \\
bqp1000-3 & 1000 & $-371236$ & $>894.9$ (0) & $>977.4$ (0) & $1.284$ (100) & $2.059$ (100) & $86.96$ (11) & $1.263$ (100) \\
bqp1000-4 & 1000 & $-370675$ & $>902.8$ (0) & $>845$ (0) & $1.282$ (100) & $2.054$ (100) & $501.3$ (2) & $1.264$ (100) \\
bqp1000-5 & 1000 & $-352760$ & $>896.4$ (0) & $>972.3$ (0) & $591.1$ (1) & $943.6$ (1) & $>1006$ (0) & $192.1$ (3) \\
bqp1000-6 & 1000 & $-359629$ & $>901.3$ (0) & $>970.9$ (0) & $12.38$ (38) & $2.058$ (100) & $121.8$ (8) & $1.273$ (100) \\
bqp1000-7 & 1000 & $-371193$ & $>892.2$ (0) & $>973.6$ (0) & $1.846$ (96) & $2.058$ (100) & $333.3$ (3) & $1.266$ (100) \\
bqp1000-8 & 1000 & $-351994$ & $>895$ (0) & $>979.6$ (0) & $81.67$ (7) & $7.671$ (71) & $>1012$ (0) & $3.286$ (83) \\
bqp1000-9 & 1000 & $-349337$ & $>894.7$ (0) & $>974.5$ (0) & $1.288$ (100) & $2.057$ (100) & $1006$ (1) & $1.264$ (100) \\
bqp1000-10 & 1000 & $-351415$ & $>892.8$ (0) & $>977.5$ (0) & $13.28$ (36) & $2.051$ (100) & $>1006$ (0) & $1.268$ (100) \\
bqp2500-1 & 2500 & $-1515944$ & $>3520$ (0) & $>3355$ (0) & $5.262$ (100) & $7.522$ (100) & $>3379$ (0) & $5.214$ (100) \\
bqp2500-2 & 2500 & $-1471392$ & $>3504$ (0) & $>3345$ (0) & $35.23$ (50) & $8.796$ (98) & $>3356$ (0) & $5.248$ (100) \\
bqp2500-3 & 2500 & $-1414192$ & $>3497$ (0) & $>3336$ (0) & $5.251$ (100) & $7.46$ (100) & $>3359$ (0) & $5.188$ (100) \\
bqp2500-4 & 2500 & $-1507701$ & $>3502$ (0) & $>3335$ (0) & $5.277$ (100) & $7.498$ (100) & $>3356$ (0) & $5.223$ (100) \\
bqp2500-5 & 2500 & $-1491816$ & $>3496$ (0) & $>3336$ (0) & $26.53$ (60) & $7.466$ (100) & $>3357$ (0) & $5.204$ (99) \\
bqp2500-6 & 2500 & $-1469162$ & $>3492$ (0) & $>3336$ (0) & $33.08$ (52) & $7.438$ (99) & $>3352$ (0) & $7.465$ (96) \\
bqp2500-7 & 2500 & $-1479040$ & $>3514$ (0) & $>3342$ (0) & $6.245$ (98) & $7.474$ (100) & $>3366$ (0) & $5.258$ (100) \\
bqp2500-8 & 2500 & $-1484199$ & $>3492$ (0) & $>3328$ (0) & $5.29$ (100) & $7.446$ (100) & $>3348$ (0) & $5.234$ (100) \\
bqp2500-9 & 2500 & $-1482413$ & $>3501$ (0) & $>3337$ (0) & $57.04$ (35) & $21.99$ (79) & $>3355$ (0) & $13.7$ (83) \\
bqp2500-10 & 2500 & $-1483355$ & $>3494$ (0) & $>3337$ (0) & $43.47$ (43) & $16.8$ (87) & $>3350$ (0) & $16.45$ (77) \\
\midrule
\multicolumn{9}{l}{\textit{K2000}}\\*
K2000 & 2000 & $33337$ & $>3724$ (0) & $>3766$ (0) & $89.15$ (29) & $30.06$ (70) & $65.99$ (43) & $23.34$ (72) \\
\end{longtable}
\endgroup
\begingroup
\setlength{\tabcolsep}{6pt}
\renewcommand{\arraystretch}{1.10}
\fontsize{9pt}{11pt}\selectfont
\begin{longtable}{@{}l*{6}{r}@{}}
\caption{Time to target for the Max-Cut and QUBO benchmark set.
For each of the 132 instances, the target is a final relative gap of at most
$1\%$. Entries give $\mathrm{TTT}_{99}$ in seconds,
calculated from final-output hit rates and mean batch runtimes, with
target hits out of 100 independent runs in parentheses. Instance sizes
and the best-known objective values are given in Table~\ref{tab:full_performance}.
Zero-hit entries follow the empirical $>L$ convention in Section~S2.1.}\label{tab:full_target}\\
\toprule
Instance & \multicolumn{3}{c}{Ballistic variants} & \multicolumn{3}{c}{Discrete variants} \\
\cmidrule(lr){2-4}\cmidrule(lr){5-7}
 & bSB & TEbSB & PLbSB & dSB & TEdSB & PLdSB \\
\midrule
\endfirsthead
\multicolumn{7}{l}{\tablename\ \thetable\ (continued)}\\
\multicolumn{7}{l}{\textit{$\mathrm{TTT}_{99}$ (s), gap $\leq1\%$; parentheses give the number of hits on the $1\%$ target in 100 runs.}}\\
\toprule
Instance & \multicolumn{3}{c}{Ballistic variants} & \multicolumn{3}{c}{Discrete variants} \\
\cmidrule(lr){2-4}\cmidrule(lr){5-7}
 & bSB & TEbSB & PLbSB & dSB & TEdSB & PLdSB \\
\midrule
\endhead
\midrule
\multicolumn{7}{r}{Continued on next page}\\
\endfoot
\bottomrule
\endlastfoot
\multicolumn{7}{l}{\textit{Gset}}\\*
G1 & $1.417$ (100) & $1.974$ (100) & $0.7662$ (100) & $1.433$ (100) & $1.982$ (100) & $0.739$ (100) \\
G2 & $1.418$ (100) & $1.976$ (100) & $0.7652$ (100) & $1.434$ (100) & $1.985$ (100) & $0.737$ (100) \\
G3 & $1.415$ (100) & $2.029$ (100) & $0.7597$ (100) & $1.435$ (100) & $2.017$ (100) & $0.7366$ (100) \\
G4 & $1.417$ (100) & $2.957$ (96) & $0.762$ (100) & $1.44$ (100) & $2.022$ (100) & $0.7358$ (100) \\
G5 & $1.417$ (100) & $3.164$ (95) & $0.7626$ (100) & $1.433$ (100) & $1.966$ (100) & $0.7363$ (100) \\
G6 & $15.71$ (34) & $7.845$ (69) & $0.7539$ (100) & $1.432$ (100) & $1.963$ (100) & $0.7442$ (100) \\
G7 & $>670.4$ (0) & $4.416$ (87) & $0.7516$ (100) & $1.491$ (100) & $1.967$ (100) & $0.7414$ (100) \\
G8 & $1.416$ (100) & $2.013$ (100) & $0.751$ (100) & $1.49$ (100) & $2.012$ (100) & $0.7431$ (100) \\
G9 & $1.473$ (100) & $7.902$ (69) & $0.7522$ (100) & $1.437$ (100) & $1.964$ (100) & $0.7444$ (100) \\
G10 & $1.465$ (100) & $3.384$ (93) & $0.754$ (100) & $1.435$ (100) & $2.02$ (100) & $0.7456$ (100) \\
G11 & $>488.3$ (0) & $45.87$ (16) & $0.527$ (100) & $1.089$ (100) & $2.122$ (98) & $0.549$ (100) \\
G12 & $>490.3$ (0) & $7.41$ (66) & $0.5301$ (100) & $1.094$ (100) & $1.808$ (100) & $0.5504$ (100) \\
G13 & $>493.7$ (0) & $24.38$ (28) & $0.5371$ (100) & $1.105$ (100) & $3.269$ (92) & $0.556$ (100) \\
G14 & $1.105$ (100) & $1.769$ (100) & $0.5699$ (100) & $1.132$ (100) & $1.843$ (100) & $0.565$ (100) \\
G15 & $1.104$ (100) & $1.837$ (100) & $0.5702$ (100) & $1.172$ (100) & $1.763$ (100) & $0.5642$ (100) \\
G16 & $1.101$ (100) & $1.743$ (100) & $0.5695$ (100) & $1.124$ (100) & $1.812$ (100) & $0.565$ (100) \\
G17 & $1.094$ (100) & $1.738$ (100) & $0.569$ (100) & $1.12$ (100) & $1.802$ (100) & $0.5643$ (100) \\
G18 & $>527.7$ (0) & $8.062$ (63) & $0.5673$ (100) & $1.123$ (100) & $1.813$ (100) & $0.5616$ (100) \\
G19 & $>498.9$ (0) & $>484.2$ (0) & $0.569$ (100) & $1.117$ (100) & $1.77$ (100) & $0.5617$ (100) \\
G20 & $17.64$ (25) & $8.212$ (63) & $0.5688$ (100) & $1.124$ (100) & $1.784$ (100) & $0.5633$ (100) \\
G21 & $>506.2$ (0) & $42.84$ (17) & $0.5671$ (100) & $1.122$ (100) & $2.054$ (98) & $0.5615$ (100) \\
G22 & $2.079$ (100) & $2.295$ (100) & $1.272$ (100) & $2.226$ (100) & $2.399$ (100) & $1.233$ (100) \\
G23 & $2.02$ (100) & $2.303$ (100) & $1.277$ (100) & $2.187$ (100) & $2.368$ (100) & $1.237$ (100) \\
G24 & $2.124$ (100) & $2.245$ (100) & $1.277$ (100) & $2.126$ (100) & $2.425$ (100) & $1.235$ (100) \\
G25 & $2.081$ (100) & $2.24$ (100) & $1.278$ (100) & $2.136$ (100) & $2.367$ (100) & $1.237$ (100) \\
G26 & $2.015$ (100) & $2.242$ (100) & $1.276$ (100) & $2.237$ (100) & $2.372$ (100) & $1.237$ (100) \\
G27 & $>995.5$ (0) & $2.3$ (100) & $1.274$ (100) & $2.231$ (100) & $2.377$ (100) & $1.246$ (100) \\
G28 & $949.4$ (1) & $2.248$ (100) & $1.276$ (100) & $2.126$ (100) & $2.317$ (100) & $1.25$ (100) \\
G29 & $2.51$ (98) & $6.238$ (81) & $1.274$ (100) & $2.188$ (100) & $2.419$ (100) & $1.25$ (100) \\
G30 & $2.029$ (100) & $4.9$ (88) & $1.271$ (100) & $2.184$ (100) & $2.326$ (100) & $1.249$ (100) \\
G31 & $39.47$ (21) & $2.242$ (100) & $1.271$ (100) & $2.128$ (100) & $2.327$ (100) & $1.246$ (100) \\
G32 & $>749.3$ (0) & $82.81$ (10) & $1.007$ (100) & $1.769$ (100) & $3.918$ (90) & $1.037$ (100) \\
G33 & $2.198$ (97) & $21.56$ (33) & $1.021$ (100) & $1.754$ (100) & $5.442$ (81) & $1.054$ (100) \\
G34 & $1.633$ (100) & $36.91$ (21) & $0.9983$ (100) & $1.764$ (100) & $4.08$ (89) & $1.029$ (100) \\
G35 & $1.755$ (100) & $2.031$ (100) & $1.136$ (100) & $1.873$ (100) & $2.112$ (100) & $1.098$ (100) \\
G36 & $1.751$ (100) & $2.034$ (100) & $1.134$ (100) & $1.873$ (100) & $2.071$ (100) & $1.095$ (100) \\
G37 & $1.76$ (100) & $1.981$ (100) & $1.135$ (100) & $1.874$ (100) & $2.069$ (100) & $1.098$ (100) \\
G38 & $1.75$ (100) & $1.976$ (100) & $1.133$ (100) & $1.87$ (100) & $2.077$ (100) & $1.096$ (100) \\
G39 & $>800.2$ (0) & $176.5$ (5) & $1.617$ (96) & $1.863$ (100) & $2.095$ (100) & $1.098$ (100) \\
G40 & $>803.7$ (0) & $>924.2$ (0) & $10.51$ (39) & $1.924$ (100) & $2.715$ (97) & $1.093$ (100) \\
G41 & $>828.1$ (0) & $125.6$ (7) & $16.54$ (27) & $1.864$ (100) & $2.118$ (99) & $1.097$ (100) \\
G42 & $>806.9$ (0) & $222.6$ (4) & $3.04$ (82) & $1.882$ (100) & $2.054$ (100) & $1.098$ (100) \\
G43 & $1.251$ (100) & $1.825$ (100) & $0.6656$ (100) & $1.221$ (100) & $1.78$ (100) & $0.6506$ (100) \\
G44 & $1.194$ (100) & $1.821$ (100) & $0.6681$ (100) & $1.22$ (100) & $1.83$ (100) & $0.6527$ (100) \\
G45 & $1.248$ (100) & $1.813$ (100) & $0.6668$ (100) & $1.22$ (100) & $1.772$ (100) & $0.6493$ (100) \\
G46 & $1.24$ (100) & $1.817$ (100) & $0.6647$ (100) & $1.267$ (100) & $1.78$ (100) & $0.6518$ (100) \\
G47 & $1.194$ (100) & $1.812$ (100) & $0.6675$ (100) & $1.223$ (100) & $1.836$ (100) & $0.6504$ (100) \\
G48 & $2.357$ (100) & $38.54$ (26) & $1.577$ (100) & $2.516$ (100) & $10.38$ (70) & $1.632$ (100) \\
G49 & $2.358$ (100) & $4.007$ (95) & $1.584$ (100) & $2.512$ (100) & $2.838$ (100) & $1.64$ (100) \\
G50 & $2.361$ (100) & $2.535$ (100) & $1.585$ (100) & $2.505$ (100) & $2.73$ (100) & $1.638$ (100) \\
G51 & $1.149$ (100) & $1.802$ (100) & $0.6233$ (100) & $1.176$ (100) & $1.775$ (100) & $0.6131$ (100) \\
G52 & $1.154$ (100) & $1.859$ (100) & $0.6212$ (100) & $1.178$ (100) & $1.767$ (100) & $0.611$ (100) \\
G53 & $1.144$ (100) & $1.766$ (100) & $0.6225$ (100) & $1.175$ (100) & $1.783$ (100) & $0.6113$ (100) \\
G54 & $1.148$ (100) & $1.758$ (100) & $0.6241$ (100) & $1.173$ (100) & $1.763$ (100) & $0.613$ (100) \\
G55 & $4.396$ (100) & $4.467$ (100) & $3.301$ (100) & $4.732$ (100) & $4.826$ (100) & $3.249$ (100) \\
G56 & $>2012$ (0) & $51.94$ (33) & $3.315$ (100) & $4.736$ (100) & $28.93$ (54) & $3.268$ (100) \\
G57 & $4.435$ (99) & $283.2$ (7) & $11.12$ (73) & $4.777$ (100) & $165.9$ (13) & $3.275$ (100) \\
G58 & $4.753$ (100) & $4.911$ (100) & $3.488$ (100) & $5.206$ (100) & $5.23$ (100) & $3.417$ (100) \\
G59 & $>2225$ (0) & $2258$ (1) & $>1596$ (0) & $5.155$ (100) & $5.168$ (100) & $3.414$ (100) \\
G60 & $7.333$ (100) & $7.452$ (100) & $5.521$ (100) & $7.873$ (100) & $7.856$ (100) & $5.748$ (100) \\
G61 & $>3374$ (0) & $210.5$ (15) & $5.557$ (100) & $7.753$ (100) & $84.36$ (35) & $5.79$ (100) \\
G62 & $>3276$ (0) & $3378$ (1) & $61.32$ (34) & $7.721$ (100) & $3619$ (1) & $5.782$ (100) \\
G63 & $8.697$ (98) & $7.637$ (100) & $5.615$ (100) & $7.925$ (100) & $8.163$ (100) & $5.816$ (100) \\
G64 & $>3435$ (0) & $>3502$ (0) & $>2572$ (0) & $7.872$ (100) & $8.092$ (100) & $5.816$ (100) \\
G65 & $>3779$ (0) & $>3844$ (0) & $149.7$ (18) & $8.956$ (100) & $4230$ (1) & $6.802$ (100) \\
G66 & $>4339$ (0) & $>4502$ (0) & $>3385$ (0) & $10.14$ (100) & $>4762$ (0) & $7.793$ (100) \\
G67 & $>4708$ (0) & $4853$ (1) & $114.6$ (28) & $11.07$ (100) & $5130$ (1) & $8.618$ (100) \\
G70 & $104.2$ (34) & $9.75$ (99) & $7.616$ (100) & $10.11$ (100) & $>4759$ (0) & $8.051$ (100) \\
G72 & $>4708$ (0) & $>4844$ (0) & $3712$ (1) & $10.94$ (100) & $>5130$ (0) & $8.549$ (100) \\
G77 & $>6350$ (0) & $>6530$ (0) & $338.9$ (14) & $14.82$ (100) & $>6928$ (0) & $11.72$ (100) \\
G81 & $>8896$ (0) & $>9130$ (0) & $7195$ (1) & $20.74$ (100) & $>9693$ (0) & $16.6$ (100) \\
\midrule
\multicolumn{7}{l}{\textit{Beasley QUBO}}\\*
bqp50-1 & $0.9005$ (100) & $0.8274$ (100) & $0.4895$ (100) & $0.874$ (100) & $0.8539$ (100) & $0.4519$ (100) \\
bqp50-2 & $0.8837$ (100) & $0.8221$ (100) & $0.4419$ (100) & $0.8858$ (100) & $1.616$ (100) & $0.4457$ (100) \\
bqp50-3 & $0.835$ (100) & $0.8132$ (100) & $0.4436$ (100) & $0.8586$ (100) & $0.8321$ (100) & $0.4489$ (100) \\
bqp50-4 & $>379.9$ (0) & $0.8147$ (100) & $0.453$ (100) & $0.8578$ (100) & $1.378$ (100) & $0.4504$ (100) \\
bqp50-5 & $0.8277$ (100) & $0.8005$ (100) & $0.4506$ (100) & $0.8549$ (100) & $1.411$ (100) & $0.4536$ (100) \\
bqp50-6 & $0.8232$ (100) & $0.7956$ (100) & $0.4434$ (100) & $0.8485$ (100) & $0.8152$ (100) & $0.445$ (100) \\
bqp50-7 & $0.8351$ (100) & $0.7993$ (100) & $0.4451$ (100) & $0.8508$ (100) & $0.8238$ (100) & $0.4484$ (100) \\
bqp50-8 & $0.8379$ (100) & $0.801$ (100) & $0.4402$ (100) & $0.8529$ (100) & $0.8268$ (100) & $0.4438$ (100) \\
bqp50-9 & $0.8404$ (100) & $0.8074$ (100) & $0.443$ (100) & $0.8604$ (100) & $1.613$ (100) & $0.4451$ (100) \\
bqp50-10 & $0.8357$ (100) & $0.8118$ (100) & $0.445$ (100) & $0.8648$ (100) & $1.611$ (100) & $0.4471$ (100) \\
bqp100-1 & $0.8468$ (100) & $1.611$ (100) & $0.4592$ (100) & $0.8738$ (100) & $1.62$ (100) & $0.4605$ (100) \\
bqp100-2 & $0.8531$ (100) & $0.8268$ (100) & $0.4603$ (100) & $0.8865$ (100) & $1.602$ (100) & $0.46$ (100) \\
bqp100-3 & $0.8618$ (100) & $0.8247$ (100) & $0.4604$ (100) & $0.8716$ (100) & $1.627$ (100) & $0.4661$ (100) \\
bqp100-4 & $0.857$ (100) & $0.8377$ (100) & $0.463$ (100) & $0.8802$ (100) & $1.621$ (100) & $0.464$ (100) \\
bqp100-5 & $0.8517$ (100) & $0.8214$ (100) & $0.4582$ (100) & $0.8782$ (100) & $1.612$ (100) & $0.4608$ (100) \\
bqp100-6 & $0.8581$ (100) & $0.8301$ (100) & $0.46$ (100) & $0.877$ (100) & $1.61$ (100) & $0.4632$ (100) \\
bqp100-7 & $0.8523$ (100) & $0.8277$ (100) & $0.4613$ (100) & $0.8765$ (100) & $1.598$ (100) & $0.4631$ (100) \\
bqp100-8 & $0.851$ (100) & $0.8217$ (100) & $0.4598$ (100) & $0.8811$ (100) & $1.61$ (100) & $0.4608$ (100) \\
bqp100-9 & $0.8535$ (100) & $0.8241$ (100) & $0.4618$ (100) & $0.8835$ (100) & $1.337$ (100) & $0.4622$ (100) \\
bqp100-10 & $0.8541$ (100) & $0.823$ (100) & $0.4585$ (100) & $0.8731$ (100) & $1.628$ (100) & $0.4581$ (100) \\
bqp250-1 & $0.8908$ (100) & $1.611$ (100) & $0.4867$ (100) & $0.9065$ (100) & $1.624$ (100) & $0.4885$ (100) \\
bqp250-2 & $>399.8$ (0) & $1.303$ (95) & $0.4864$ (100) & $0.9009$ (100) & $1.627$ (100) & $0.4874$ (100) \\
bqp250-3 & $0.876$ (100) & $0.8489$ (100) & $0.4859$ (100) & $0.9021$ (100) & $1.63$ (100) & $0.4853$ (100) \\
bqp250-4 & $0.8814$ (100) & $0.8461$ (100) & $0.4856$ (100) & $0.9043$ (100) & $1.622$ (100) & $0.4866$ (100) \\
bqp250-5 & $0.8793$ (100) & $0.8497$ (100) & $0.4892$ (100) & $0.9$ (100) & $1.628$ (100) & $0.4881$ (100) \\
bqp250-6 & $0.8813$ (100) & $0.8516$ (100) & $0.4881$ (100) & $0.9149$ (100) & $1.625$ (100) & $0.4896$ (100) \\
bqp250-7 & $0.8872$ (100) & $0.8496$ (100) & $0.4874$ (100) & $0.9095$ (100) & $1.619$ (100) & $0.4885$ (100) \\
bqp250-8 & $0.8762$ (100) & $3.509$ (88) & $0.4872$ (100) & $0.9064$ (100) & $1.627$ (100) & $0.4875$ (100) \\
bqp250-9 & $0.8812$ (100) & $0.8487$ (100) & $0.4855$ (100) & $0.9121$ (100) & $1.636$ (100) & $0.4865$ (100) \\
bqp250-10 & $0.8775$ (100) & $0.8475$ (100) & $0.4877$ (100) & $0.9044$ (100) & $1.634$ (100) & $0.4877$ (100) \\
bqp500-1 & $1.006$ (100) & $0.9661$ (100) & $0.592$ (100) & $1.03$ (100) & $1.652$ (100) & $0.5934$ (100) \\
bqp500-2 & $1.001$ (100) & $0.9643$ (100) & $0.5887$ (100) & $1.021$ (100) & $1.651$ (100) & $0.59$ (100) \\
bqp500-3 & $0.9998$ (100) & $0.9691$ (100) & $0.5877$ (100) & $1.027$ (100) & $1.648$ (100) & $0.5893$ (100) \\
bqp500-4 & $1.013$ (100) & $1.645$ (100) & $0.5844$ (100) & $1.028$ (100) & $1.666$ (100) & $0.5849$ (100) \\
bqp500-5 & $1.005$ (100) & $0.9663$ (100) & $0.5826$ (100) & $1.037$ (100) & $1.665$ (100) & $0.5862$ (100) \\
bqp500-6 & $1.005$ (100) & $0.973$ (100) & $0.5856$ (100) & $1.026$ (100) & $1.665$ (100) & $0.5882$ (100) \\
bqp500-7 & $1.001$ (100) & $0.9703$ (100) & $0.587$ (100) & $1.035$ (100) & $1.659$ (100) & $0.5871$ (100) \\
bqp500-8 & $1.005$ (100) & $0.9672$ (100) & $0.5857$ (100) & $1.043$ (100) & $1.653$ (100) & $0.5879$ (100) \\
bqp500-9 & $1.003$ (100) & $1.548$ (100) & $0.5869$ (100) & $1.035$ (100) & $1.648$ (100) & $0.5901$ (100) \\
bqp500-10 & $1.001$ (100) & $1.64$ (100) & $0.5857$ (100) & $1.03$ (100) & $1.662$ (100) & $0.5911$ (100) \\
bqp1000-1 & $1.93$ (100) & $2.091$ (100) & $1.282$ (100) & $2.024$ (100) & $2.202$ (100) & $1.265$ (100) \\
bqp1000-2 & $1.936$ (100) & $1.956$ (100) & $1.299$ (100) & $2.01$ (100) & $2.197$ (100) & $1.28$ (100) \\
bqp1000-3 & $1.953$ (100) & $2.133$ (100) & $1.284$ (100) & $2.059$ (100) & $2.201$ (100) & $1.263$ (100) \\
bqp1000-4 & $1.97$ (100) & $1.844$ (100) & $1.282$ (100) & $2.054$ (100) & $2.199$ (100) & $1.264$ (100) \\
bqp1000-5 & $1.956$ (100) & $2.122$ (100) & $1.29$ (100) & $2.059$ (100) & $2.197$ (100) & $1.271$ (100) \\
bqp1000-6 & $1.967$ (100) & $2.119$ (100) & $1.286$ (100) & $2.058$ (100) & $2.205$ (100) & $1.273$ (100) \\
bqp1000-7 & $1.947$ (100) & $2.125$ (100) & $1.29$ (100) & $2.058$ (100) & $2.204$ (100) & $1.266$ (100) \\
bqp1000-8 & $1.953$ (100) & $2.138$ (100) & $1.287$ (100) & $2.062$ (100) & $2.209$ (100) & $1.264$ (100) \\
bqp1000-9 & $1.953$ (100) & $2.127$ (100) & $1.288$ (100) & $2.057$ (100) & $2.196$ (100) & $1.264$ (100) \\
bqp1000-10 & $1.948$ (100) & $2.133$ (100) & $1.286$ (100) & $2.051$ (100) & $2.195$ (100) & $1.268$ (100) \\
bqp2500-1 & $7.683$ (100) & $7.322$ (100) & $5.262$ (100) & $7.522$ (100) & $7.375$ (100) & $5.214$ (100) \\
bqp2500-2 & $7.647$ (100) & $7.301$ (100) & $5.302$ (100) & $7.472$ (100) & $7.325$ (100) & $5.248$ (100) \\
bqp2500-3 & $7.633$ (100) & $7.28$ (100) & $5.251$ (100) & $7.46$ (100) & $7.33$ (100) & $5.188$ (100) \\
bqp2500-4 & $7.643$ (100) & $7.279$ (100) & $5.277$ (100) & $7.498$ (100) & $7.325$ (100) & $5.223$ (100) \\
bqp2500-5 & $7.63$ (100) & $7.28$ (100) & $5.278$ (100) & $7.466$ (100) & $7.326$ (100) & $5.204$ (100) \\
bqp2500-6 & $7.622$ (100) & $7.28$ (100) & $5.273$ (100) & $7.438$ (100) & $7.315$ (100) & $5.218$ (100) \\
bqp2500-7 & $7.669$ (100) & $7.294$ (100) & $5.305$ (100) & $7.474$ (100) & $7.347$ (100) & $5.258$ (100) \\
bqp2500-8 & $7.621$ (100) & $7.264$ (100) & $5.29$ (100) & $7.446$ (100) & $7.306$ (100) & $5.234$ (100) \\
bqp2500-9 & $7.642$ (100) & $7.282$ (100) & $5.335$ (100) & $7.452$ (100) & $7.321$ (100) & $5.273$ (100) \\
bqp2500-10 & $7.625$ (100) & $7.283$ (100) & $5.306$ (100) & $7.445$ (100) & $7.312$ (100) & $5.25$ (100) \\
\midrule
\multicolumn{7}{l}{\textit{K2000}}\\*
K2000 & $8.127$ (100) & $8.218$ (100) & $6.63$ (100) & $7.858$ (100) & $8.055$ (100) & $6.451$ (100) \\
\end{longtable}
\endgroup

\begingroup
\setlength{\tabcolsep}{3pt}
\renewcommand{\arraystretch}{1.10}
\fontsize{9pt}{11pt}\selectfont
\begin{longtable}{@{}lrrr@{\hspace{12pt}}lrrr@{}}
\caption{Coupling scales and selected integration steps for bSB and dSB.
For each of the 132 instances, bSB and dSB share the coupling scale
$\xi$. Step entries show either a value selected in every run
or the observed [minimum, maximum] range across 100 runs.}\label{tab:sb_parameters}\\
\toprule
Instance & $\xi$ & bSB $\Delta t$ & dSB $\Delta t$ & Instance & $\xi$ & bSB $\Delta t$ & dSB $\Delta t$ \\
\midrule
\endfirsthead
\multicolumn{8}{l}{\tablename\ \thetable\ (continued)}\\
\toprule
Instance & $\xi$ & bSB $\Delta t$ & dSB $\Delta t$ & Instance & $\xi$ & bSB $\Delta t$ & dSB $\Delta t$ \\
\midrule
\endhead
\midrule
\multicolumn{8}{r}{Continued on next page}\\
\endfoot
\bottomrule
\endlastfoot
G1 & $0.07217$ & $0.75$ & $[0.25,0.75]$ & G67 & $0.25$ & $[0.75,1.25]$ & $[1,1.25]$ \\
G2 & $0.07217$ & $[0.25,0.75]$ & $[0.25,0.75]$ & G70 & $0.3536$ & $[0.5,1.25]$ & $[0.5,1]$ \\
G3 & $0.07217$ & $[0.5,0.75]$ & $[0.25,0.75]$ & G72 & $0.25$ & $[1,1.25]$ & $[0.75,1.25]$ \\
G4 & $0.07217$ & $[0.25,0.75]$ & $[0.25,0.75]$ & G77 & $0.25$ & $[0.75,1.25]$ & $[1,1.25]$ \\
G5 & $0.07217$ & $[0.25,0.75]$ & $[0.25,0.75]$ & G81 & $0.25$ & $[0.75,1.25]$ & $[1,1.25]$ \\
G6 & $0.07217$ & $[0.25,0.75]$ & $[1,1.25]$ & bqp50-1 & $0.006546$ & $0.25$ & $[0.25,1]$ \\
G7 & $0.07217$ & $[0.25,0.75]$ & $[0.75,1.25]$ & bqp50-2 & $0.006428$ & $0.25$ & $[1,1.25]$ \\
G8 & $0.07217$ & $[0.25,0.5]$ & $[0.75,1.25]$ & bqp50-3 & $0.00626$ & $0.25$ & $[0.25,0.5]$ \\
G9 & $0.07217$ & $[0.25,1.25]$ & $[0.5,1.25]$ & bqp50-4 & $0.006647$ & $0.75$ & $[0.25,1.25]$ \\
G10 & $0.07217$ & $[0.25,0.75]$ & $[0.25,1.25]$ & bqp50-5 & $0.006177$ & $0.25$ & $[0.5,1.25]$ \\
G11 & $0.2498$ & $[0.25,1.25]$ & $[0.75,1.25]$ & bqp50-6 & $0.007287$ & $0.25$ & $[0.25,1]$ \\
G12 & $0.2498$ & $[0.25,1.25]$ & $[0.5,1.25]$ & bqp50-7 & $0.006368$ & $0.25$ & $[0.5,1]$ \\
G13 & $0.2498$ & $[0.25,1]$ & $[0.25,1.25]$ & bqp50-8 & $0.006171$ & $0.25$ & $[0.75,1]$ \\
G14 & $0.1459$ & $[0.25,1]$ & $[0.25,1]$ & bqp50-9 & $0.006368$ & $0.25$ & $[0.75,1.25]$ \\
G15 & $0.1464$ & $[0.25,1]$ & $[0.5,1]$ & bqp50-10 & $0.006524$ & $0.25$ & $[0.25,1]$ \\
G16 & $0.1462$ & $[0.5,1]$ & $[0.5,1]$ & bqp100-1 & $0.004649$ & $0.25$ & $[0.5,1.25]$ \\
G17 & $0.1463$ & $[0.25,1]$ & $[0.25,1]$ & bqp100-2 & $0.00461$ & $[0.25,0.5]$ & $[0.5,1.25]$ \\
G18 & $0.1459$ & $[0.25,1.25]$ & $[0.25,1.25]$ & bqp100-3 & $0.004577$ & $0.25$ & $[0.25,1.25]$ \\
G19 & $0.1464$ & $[0.25,1.25]$ & $[0.5,1.25]$ & bqp100-4 & $0.004638$ & $0.25$ & $[0.5,1.25]$ \\
G20 & $0.1462$ & $[0.25,1.25]$ & $[1,1.25]$ & bqp100-5 & $0.004896$ & $0.25$ & $[1,1.25]$ \\
G21 & $0.1463$ & $[0.25,1.25]$ & $[0.25,1.25]$ & bqp100-6 & $0.004473$ & $[0.25,0.5]$ & $[0.5,1.25]$ \\
G22 & $0.1118$ & $[0.25,1]$ & $[0.5,1]$ & bqp100-7 & $0.004576$ & $0.25$ & $[0.5,1.25]$ \\
G23 & $0.1118$ & $[0.25,0.75]$ & $[0.25,1]$ & bqp100-8 & $0.004272$ & $0.25$ & $[0.75,1]$ \\
G24 & $0.1118$ & $[0.25,1]$ & $[0.5,1]$ & bqp100-9 & $0.0045$ & $0.25$ & $[0.75,1.25]$ \\
G25 & $0.1118$ & $[0.25,1]$ & $[0.25,1]$ & bqp100-10 & $0.004359$ & $0.25$ & $[0.5,1.25]$ \\
G26 & $0.1118$ & $[0.25,1]$ & $[0.25,1]$ & bqp250-1 & $0.002739$ & $[0.25,0.75]$ & $[0.5,1.25]$ \\
G27 & $0.1118$ & $[0.25,0.75]$ & $[0.5,1.25]$ & bqp250-2 & $0.00282$ & $[0.25,1]$ & $[0.75,1.25]$ \\
G28 & $0.1118$ & $[0.25,0.5]$ & $[0.5,1.25]$ & bqp250-3 & $0.002864$ & $0.5$ & $[0.5,1.25]$ \\
G29 & $0.1118$ & $[0.25,1.25]$ & $[0.5,1.25]$ & bqp250-4 & $0.002813$ & $0.25$ & $[0.5,1.25]$ \\
G30 & $0.1118$ & $[0.25,1.25]$ & $[0.5,1.25]$ & bqp250-5 & $0.002745$ & $0.25$ & $[0.5,1.25]$ \\
G31 & $0.1118$ & $[0.25,0.75]$ & $[0.5,1.25]$ & bqp250-6 & $0.002835$ & $0.5$ & $[0.5,1.25]$ \\
G32 & $0.2499$ & $[0.25,1.25]$ & $[0.75,1.25]$ & bqp250-7 & $0.002815$ & $0.25$ & $[0.75,1.25]$ \\
G33 & $0.2499$ & $[0.25,1.25]$ & $[0.75,1.25]$ & bqp250-8 & $0.002849$ & $[0.5,0.75]$ & $[0.75,1.25]$ \\
G34 & $0.2499$ & $[0.5,1.25]$ & $[0.75,1.25]$ & bqp250-9 & $0.002788$ & $0.25$ & $[0.75,1.25]$ \\
G35 & $0.1457$ & $[0.25,1]$ & $[0.5,1]$ & bqp250-10 & $0.002923$ & $0.75$ & $[0.75,1.25]$ \\
G36 & $0.1457$ & $[0.25,1]$ & $[0.5,1]$ & bqp500-1 & $0.002031$ & $0.25$ & $[0.75,1.25]$ \\
G37 & $0.1456$ & $[0.25,1]$ & $[0.25,1]$ & bqp500-2 & $0.002003$ & $[0.25,0.5]$ & $[0.75,1.25]$ \\
G38 & $0.1456$ & $[0.25,1]$ & $[0.5,1]$ & bqp500-3 & $0.002019$ & $0.25$ & $[1,1.25]$ \\
G39 & $0.1457$ & $[0.25,1.25]$ & $[0.25,1.25]$ & bqp500-4 & $0.00205$ & $[1,1.25]$ & $[0.5,1.25]$ \\
G40 & $0.1457$ & $[0.25,1.25]$ & $[0.5,1.25]$ & bqp500-5 & $0.001989$ & $0.5$ & $[0.75,1.25]$ \\
G41 & $0.1456$ & $[0.25,1.25]$ & $[0.5,1.25]$ & bqp500-6 & $0.002014$ & $0.5$ & $[0.75,1.25]$ \\
G42 & $0.1456$ & $[0.25,1.25]$ & $[0.5,1.25]$ & bqp500-7 & $0.001989$ & $0.25$ & $[0.25,1.25]$ \\
G43 & $0.1118$ & $[0.25,0.5]$ & $[0.25,0.75]$ & bqp500-8 & $0.00207$ & $0.25$ & $[0.75,1.25]$ \\
G44 & $0.1118$ & $[0.25,1]$ & $[0.5,0.75]$ & bqp500-9 & $0.002027$ & $[0.75,1]$ & $[0.75,1.25]$ \\
G45 & $0.1118$ & $[0.25,0.5]$ & $[0.5,1]$ & bqp500-10 & $0.002003$ & $0.5$ & $[0.75,1.25]$ \\
G46 & $0.1118$ & $[0.25,1]$ & $[0.25,1]$ & bqp1000-1 & $0.001419$ & $1.25$ & $[1,1.25]$ \\
G47 & $0.1118$ & $0.25$ & $[0.25,1]$ & bqp1000-2 & $0.001425$ & $[0.75,1.25]$ & $[0.75,1.25]$ \\
G48 & $0.25$ & $[0.5,1.25]$ & $[0.25,1.25]$ & bqp1000-3 & $0.001397$ & $0.5$ & $[1,1.25]$ \\
G49 & $0.25$ & $[0.25,1.25]$ & $[0.75,1.25]$ & bqp1000-4 & $0.001408$ & $0.5$ & $[1,1.25]$ \\
G50 & $0.25$ & $[1,1.25]$ & $[0.5,1.25]$ & bqp1000-5 & $0.001426$ & $[0.75,1]$ & $[0.25,1.25]$ \\
G51 & $0.1454$ & $[0.25,1]$ & $[0.5,1]$ & bqp1000-6 & $0.001403$ & $0.75$ & $[0.5,1.25]$ \\
G52 & $0.1453$ & $[0.25,1]$ & $[0.5,1]$ & bqp1000-7 & $0.001403$ & $0.25$ & $[0.75,1.25]$ \\
G53 & $0.1453$ & $[0.25,1]$ & $[0.5,1]$ & bqp1000-8 & $0.001427$ & $1.25$ & $[0.5,1.25]$ \\
G54 & $0.1453$ & $[0.25,1]$ & $[0.5,1]$ & bqp1000-9 & $0.001424$ & $[0.5,1.25]$ & $[0.75,1.25]$ \\
G55 & $0.2236$ & $[0.25,1.25]$ & $[0.5,1]$ & bqp1000-10 & $0.001431$ & $0.25$ & $[0.75,1.25]$ \\
G56 & $0.2236$ & $[0.25,1.25]$ & $[0.5,1.25]$ & bqp2500-1 & $0.0008853$ & $1$ & $[0.5,1.25]$ \\
G57 & $0.25$ & $[0.75,1.25]$ & $[0.75,1.25]$ & bqp2500-2 & $0.0008993$ & $0.25$ & $[0.25,1.25]$ \\
G58 & $0.1454$ & $[0.25,1]$ & $[0.5,1]$ & bqp2500-3 & $0.0008977$ & $[0.25,1]$ & $[0.5,1.25]$ \\
G59 & $0.1454$ & $[0.25,1.25]$ & $[0.75,1.25]$ & bqp2500-4 & $0.0008896$ & $[0.5,1]$ & $[1,1.25]$ \\
G60 & $0.2259$ & $[0.5,1.25]$ & $[0.5,1]$ & bqp2500-5 & $0.0008967$ & $[0.5,1]$ & $[0.5,1.25]$ \\
G61 & $0.2259$ & $[0.25,1.25]$ & $[0.5,1.25]$ & bqp2500-6 & $0.0008957$ & $[0.75,1.25]$ & $[0.5,1.25]$ \\
G62 & $0.25$ & $[0.75,1.25]$ & $[0.75,1.25]$ & bqp2500-7 & $0.0008939$ & $[0.75,1.25]$ & $[0.5,1.25]$ \\
G63 & $0.1453$ & $[0.25,1]$ & $[0.5,1]$ & bqp2500-8 & $0.0008959$ & $0.75$ & $[1,1.25]$ \\
G64 & $0.1453$ & $[0.25,1.25]$ & $[0.75,1.25]$ & bqp2500-9 & $0.0008884$ & $[0.75,1]$ & $[0.5,1.25]$ \\
G65 & $0.25$ & $[0.5,1.25]$ & $[0.75,1.25]$ & bqp2500-10 & $0.0008908$ & $[0.5,1.25]$ & $[0.25,1.25]$ \\
G66 & $0.25$ & $[0.75,1.25]$ & $[0.75,1.25]$ & K2000 & $0.01118$ & $[0.25,1]$ & $[0.5,1.25]$ \\
\end{longtable}
\endgroup
\begingroup
\setlength{\tabcolsep}{3pt}
\renewcommand{\arraystretch}{1.10}
\fontsize{9pt}{11pt}\selectfont
\begin{longtable}{@{}lrrrr@{\hspace{12pt}}lrrrr@{}}
\caption{Coupling scales and tabu-term usage in TESB.
For each of the 132 instances, TEbSB and TEdSB coupling scales are
reported as a single value if all 100 runs select the same scale,
or as the observed [minimum, maximum] range otherwise.
$n_0$ counts runs in which the tabu term is set to zero because fewer
than two warm-up trajectories qualify for the pool.}\label{tab:tesb_parameters}\\
\toprule
Instance & TEbSB $\xi$ & $n_0$ & TEdSB $\xi$ & $n_0$ & Instance & TEbSB $\xi$ & $n_0$ & TEdSB $\xi$ & $n_0$ \\
\midrule
\endfirsthead
\multicolumn{10}{l}{\tablename\ \thetable\ (continued)}\\
\toprule
Instance & TEbSB $\xi$ & $n_0$ & TEdSB $\xi$ & $n_0$ & Instance & TEbSB $\xi$ & $n_0$ & TEdSB $\xi$ & $n_0$ \\
\midrule
\endhead
\midrule
\multicolumn{10}{r}{Continued on next page}\\
\endfoot
\bottomrule
\endlastfoot
G1 & $[0.02,0.05]$ & 0 & $[0.02,0.05]$ & 0 & G67 & $[0.05,0.1]$ & 0 & $[0.08,0.1]$ & 0 \\
G2 & $[0.02,0.05]$ & 0 & $[0.02,0.05]$ & 0 & G70 & $[0.05,0.1]$ & 0 & $[0.08,0.1]$ & 0 \\
G3 & $[0.02,0.05]$ & 0 & $[0.02,0.05]$ & 0 & G72 & $[0.05,0.1]$ & 0 & $[0.08,0.1]$ & 0 \\
G4 & $[0.02,0.1]$ & 0 & $[0.02,0.05]$ & 0 & G77 & $[0.05,0.1]$ & 0 & $[0.08,0.1]$ & 0 \\
G5 & $[0.02,0.1]$ & 0 & $[0.02,0.05]$ & 0 & G81 & $[0.08,0.1]$ & 0 & $[0.08,0.1]$ & 0 \\
G6 & $[0.02,0.1]$ & 1 & $[0.05,0.1]$ & 0 & bqp50-1 & $0.02$ & 100 & $0.02$ & 100 \\
G7 & $[0.02,0.1]$ & 0 & $[0.05,0.1]$ & 0 & bqp50-2 & $0.02$ & 100 & $0.02$ & 0 \\
G8 & $[0.02,0.1]$ & 0 & $[0.05,0.1]$ & 0 & bqp50-3 & $0.02$ & 100 & $0.02$ & 100 \\
G9 & $[0.02,0.1]$ & 0 & $[0.02,0.1]$ & 0 & bqp50-4 & $0.02$ & 100 & $[0.02,0.05]$ & 26 \\
G10 & $[0.02,0.1]$ & 0 & $[0.02,0.1]$ & 0 & bqp50-5 & $0.02$ & 100 & $[0.02,0.05]$ & 22 \\
G11 & $[0.02,0.1]$ & 0 & $[0.05,0.1]$ & 0 & bqp50-6 & $0.02$ & 100 & $0.02$ & 100 \\
G12 & $[0.02,0.1]$ & 0 & $[0.05,0.1]$ & 0 & bqp50-7 & $0.02$ & 100 & $0.02$ & 100 \\
G13 & $[0.02,0.1]$ & 0 & $[0.05,0.1]$ & 0 & bqp50-8 & $0.02$ & 100 & $0.02$ & 100 \\
G14 & $[0.05,0.1]$ & 0 & $[0.05,0.1]$ & 0 & bqp50-9 & $0.02$ & 100 & $0.02$ & 0 \\
G15 & $[0.05,0.1]$ & 0 & $[0.05,0.1]$ & 0 & bqp50-10 & $0.02$ & 100 & $0.02$ & 0 \\
G16 & $[0.02,0.1]$ & 0 & $[0.05,0.1]$ & 0 & bqp100-1 & $0.02$ & 0 & $0.02$ & 0 \\
G17 & $[0.05,0.1]$ & 0 & $[0.05,0.1]$ & 0 & bqp100-2 & $0.02$ & 100 & $0.02$ & 0 \\
G18 & $[0.02,0.1]$ & 0 & $[0.05,0.1]$ & 0 & bqp100-3 & $0.02$ & 100 & $0.02$ & 0 \\
G19 & $[0.02,0.1]$ & 100 & $[0.05,0.1]$ & 0 & bqp100-4 & $0.02$ & 100 & $0.02$ & 0 \\
G20 & $[0.02,0.1]$ & 0 & $[0.05,0.1]$ & 0 & bqp100-5 & $0.02$ & 100 & $0.02$ & 0 \\
G21 & $[0.02,0.1]$ & 0 & $[0.05,0.1]$ & 0 & bqp100-6 & $0.02$ & 100 & $0.02$ & 0 \\
G22 & $[0.05,0.1]$ & 0 & $[0.02,0.1]$ & 0 & bqp100-7 & $0.05$ & 100 & $0.02$ & 0 \\
G23 & $[0.05,0.1]$ & 0 & $[0.05,0.1]$ & 0 & bqp100-8 & $0.02$ & 100 & $0.02$ & 0 \\
G24 & $[0.05,0.1]$ & 0 & $[0.05,0.1]$ & 0 & bqp100-9 & $0.02$ & 100 & $0.02$ & 37 \\
G25 & $[0.05,0.1]$ & 0 & $[0.05,0.1]$ & 0 & bqp100-10 & $0.02$ & 100 & $0.02$ & 0 \\
G26 & $[0.02,0.1]$ & 0 & $[0.05,0.1]$ & 0 & bqp250-1 & $0.02$ & 0 & $0.02$ & 0 \\
G27 & $[0.02,0.1]$ & 0 & $[0.05,0.1]$ & 0 & bqp250-2 & $[0.02,0.05]$ & 100 & $0.02$ & 0 \\
G28 & $[0.05,0.1]$ & 0 & $[0.05,0.1]$ & 0 & bqp250-3 & $0.02$ & 100 & $0.02$ & 0 \\
G29 & $[0.02,0.1]$ & 0 & $[0.05,0.1]$ & 0 & bqp250-4 & $0.02$ & 100 & $0.02$ & 0 \\
G30 & $[0.02,0.1]$ & 0 & $[0.05,0.1]$ & 0 & bqp250-5 & $0.02$ & 100 & $0.02$ & 0 \\
G31 & $[0.02,0.1]$ & 0 & $[0.05,0.1]$ & 0 & bqp250-6 & $0.02$ & 100 & $0.02$ & 0 \\
G32 & $[0.05,0.1]$ & 0 & $[0.05,0.1]$ & 0 & bqp250-7 & $[0.02,0.05]$ & 100 & $0.02$ & 0 \\
G33 & $[0.05,0.1]$ & 0 & $[0.05,0.1]$ & 0 & bqp250-8 & $0.02$ & 0 & $0.02$ & 0 \\
G34 & $[0.05,0.1]$ & 0 & $[0.05,0.1]$ & 0 & bqp250-9 & $0.02$ & 100 & $0.02$ & 0 \\
G35 & $[0.05,0.1]$ & 0 & $[0.08,0.1]$ & 0 & bqp250-10 & $[0.02,0.1]$ & 100 & $0.02$ & 0 \\
G36 & $[0.08,0.1]$ & 0 & $[0.08,0.1]$ & 0 & bqp500-1 & $0.02$ & 100 & $0.02$ & 0 \\
G37 & $[0.05,0.1]$ & 0 & $[0.05,0.1]$ & 0 & bqp500-2 & $0.02$ & 100 & $0.02$ & 0 \\
G38 & $[0.05,0.1]$ & 0 & $[0.08,0.1]$ & 0 & bqp500-3 & $0.02$ & 100 & $0.02$ & 0 \\
G39 & $[0.05,0.1]$ & 0 & $[0.05,0.1]$ & 0 & bqp500-4 & $0.02$ & 0 & $[0.02,0.05]$ & 0 \\
G40 & $[0.02,0.1]$ & 0 & $[0.05,0.1]$ & 0 & bqp500-5 & $0.02$ & 100 & $0.02$ & 0 \\
G41 & $[0.02,0.1]$ & 0 & $[0.05,0.1]$ & 0 & bqp500-6 & $0.02$ & 100 & $0.02$ & 0 \\
G42 & $[0.02,0.1]$ & 0 & $[0.05,0.1]$ & 0 & bqp500-7 & $0.02$ & 100 & $0.02$ & 0 \\
G43 & $[0.02,0.1]$ & 0 & $[0.05,0.1]$ & 0 & bqp500-8 & $0.02$ & 100 & $0.02$ & 0 \\
G44 & $[0.02,0.1]$ & 0 & $[0.05,0.1]$ & 0 & bqp500-9 & $0.02$ & 13 & $0.02$ & 0 \\
G45 & $[0.02,0.1]$ & 0 & $[0.05,0.1]$ & 0 & bqp500-10 & $[0.02,0.05]$ & 0 & $0.02$ & 0 \\
G46 & $[0.02,0.1]$ & 0 & $[0.05,0.1]$ & 0 & bqp1000-1 & $0.02$ & 0 & $0.02$ & 0 \\
G47 & $[0.02,0.1]$ & 0 & $[0.05,0.1]$ & 0 & bqp1000-2 & $0.02$ & 53 & $0.02$ & 0 \\
G48 & $[0.02,0.1]$ & 0 & $[0.05,0.1]$ & 0 & bqp1000-3 & $0.02$ & 0 & $0.02$ & 0 \\
G49 & $[0.02,0.1]$ & 0 & $[0.02,0.1]$ & 0 & bqp1000-4 & $0.02$ & 100 & $[0.02,0.05]$ & 0 \\
G50 & $[0.02,0.1]$ & 0 & $[0.05,0.1]$ & 0 & bqp1000-5 & $0.02$ & 0 & $0.02$ & 0 \\
G51 & $[0.05,0.1]$ & 0 & $[0.05,0.1]$ & 0 & bqp1000-6 & $0.02$ & 5 & $0.02$ & 0 \\
G52 & $[0.05,0.1]$ & 0 & $[0.05,0.1]$ & 0 & bqp1000-7 & $0.02$ & 0 & $0.02$ & 0 \\
G53 & $[0.05,0.1]$ & 0 & $[0.05,0.1]$ & 0 & bqp1000-8 & $0.02$ & 0 & $0.02$ & 0 \\
G54 & $[0.05,0.1]$ & 0 & $[0.05,0.1]$ & 0 & bqp1000-9 & $0.02$ & 0 & $0.02$ & 0 \\
G55 & $[0.05,0.1]$ & 0 & $[0.08,0.1]$ & 0 & bqp1000-10 & $[0.02,0.05]$ & 0 & $0.02$ & 0 \\
G56 & $[0.05,0.1]$ & 0 & $[0.05,0.1]$ & 0 & bqp2500-1 & $0.02$ & 0 & $0.02$ & 0 \\
G57 & $[0.05,0.1]$ & 0 & $[0.08,0.1]$ & 0 & bqp2500-2 & $0.02$ & 0 & $0.02$ & 0 \\
G58 & $[0.08,0.1]$ & 0 & $[0.08,0.1]$ & 0 & bqp2500-3 & $0.02$ & 0 & $0.02$ & 0 \\
G59 & $[0.02,0.1]$ & 0 & $[0.05,0.1]$ & 0 & bqp2500-4 & $0.02$ & 2 & $0.02$ & 0 \\
G60 & $[0.05,0.1]$ & 0 & $[0.05,0.1]$ & 0 & bqp2500-5 & $0.02$ & 0 & $0.02$ & 0 \\
G61 & $[0.05,0.1]$ & 0 & $[0.08,0.1]$ & 0 & bqp2500-6 & $0.02$ & 0 & $0.02$ & 0 \\
G62 & $[0.05,0.1]$ & 0 & $[0.08,0.1]$ & 0 & bqp2500-7 & $0.02$ & 0 & $0.02$ & 0 \\
G63 & $[0.08,0.1]$ & 0 & $[0.08,0.1]$ & 0 & bqp2500-8 & $0.02$ & 0 & $0.02$ & 0 \\
G64 & $[0.05,0.1]$ & 0 & $[0.08,0.1]$ & 0 & bqp2500-9 & $0.02$ & 0 & $0.02$ & 0 \\
G65 & $[0.05,0.1]$ & 0 & $[0.08,0.1]$ & 0 & bqp2500-10 & $0.02$ & 0 & $0.02$ & 0 \\
G66 & $[0.05,0.1]$ & 0 & $[0.08,0.1]$ & 0 & K2000 & $[0.02,0.05]$ & 0 & $0.02$ & 0 \\
\end{longtable}
\endgroup
\FloatBarrier

\section{Haplotype-phasing implementation and component results}
\label{sec:haplotype_protocol}

\subsection{Inputs and evaluation}

The four implementations use SNP-based QHap-fast and its HG002
chromosome-22 data~\cite{Zhang2026QHap}. Each extracts fragments from
the original BAM and constructs the same eight initial component graphs.
Tables~\ref{tab:haplotype_iterative_components} and~\ref{tab:haplotype_components}
give the component-level measurements underlying Table~3 of the main text.

Among allele-compatible calls, the QHap evaluator counts mismatched
sites for the Hamming error rate (HE) and contiguous runs of disagreement
for its switch error rate (SE). For each metric, the evaluator
compares both haplotype orientations within each phase set and retains
the smaller count. It sums these counts across the eight phase sets and
divides by 28,656 matched sites for HE and by 28,655 for SE. Zero HE and SE therefore indicate that the relative phase of
allele-compatible calls agrees with the truth within each evaluated phase set.

\subsection{Original iterative workflow configuration}

The original iterative workflow uses matched initial positions and momenta sampled
from $\mathcal U(-0.005,0.005)$. Both solvers use $\Delta t=1$ and
the original QHap coupling scale $\xi_Q=1/q$, with the signed-row-sum
normalization and positive-denominator condition defined in Section~S2.2. The PLbSB coupling substitution
uses the fixed lead-time portfolio in Figure~5(a) of the main text for every
component and outer round. QHap's stopping rule and ten-round limit
are retained. The first seven components have zero HE and SE with
either solver. All errors in Table~3(a) of the main text arise in the 16,047-site
component.

\begin{table}[!htb]
\centering
\caption{Component-level phasing accuracy and solver time in the original iterative SNP-based
QHap-fast workflow. For each initial connected component on HG002
chromosome~22, $N$ counts vertices and $|\mathcal E|$ counts nonzero
undirected edges. The PLbSB rows use the phase-leading coupling rule
within the original QHap-fast workflow. HE and SE percentages use the component
denominators $N$ and $N-1$, respectively. $T_{\mathrm{solve}}$ sums
the time of all solver calls for a component across outer rounds.
Times are averaged over two executions of each method.}
\label{tab:haplotype_iterative_components}
\begingroup
\fontsize{9pt}{11pt}\selectfont
\renewcommand{\arraystretch}{1}
\setlength{\tabcolsep}{4pt}
\begin{tabular*}{\linewidth}{@{\extracolsep{\fill}}rrrlrrr@{}}
\toprule
Component & $N$ & $|\mathcal E|$ & Solver & HE (\%) & SE (\%) & $T_{\mathrm{solve}}$ (s) \\
\midrule
1 & 278 & 14,726 & bSB & 0 & 0 & 1.703 \\
 &  &  & PLbSB & 0 & 0 & 1.743 \\
\addlinespace[2pt]
2 & 420 & 67,410 & bSB & 0 & 0 & 0.332 \\
 &  &  & PLbSB & 0 & 0 & 0.364 \\
\addlinespace[2pt]
3 & 1,522 & 181,420 & bSB & 0 & 0 & 0.532 \\
 &  &  & PLbSB & 0 & 0 & 0.546 \\
\addlinespace[2pt]
4 & 2,123 & 239,980 & bSB & 0 & 0 & 0.713 \\
 &  &  & PLbSB & 0 & 0 & 0.732 \\
\addlinespace[2pt]
5 & 389 & 39,381 & bSB & 0 & 0 & 0.319 \\
 &  &  & PLbSB & 0 & 0 & 0.363 \\
\addlinespace[2pt]
6 & 3,265 & 410,192 & bSB & 0 & 0 & 1.207 \\
 &  &  & PLbSB & 0 & 0 & 1.245 \\
\addlinespace[2pt]
7 & 4,612 & 488,971 & bSB & 0 & 0 & 3.077 \\
 &  &  & PLbSB & 0 & 0 & 3.182 \\
\addlinespace[2pt]
8 & 16,047 & 1,821,966 & bSB & 43.9210 & 0.031160 & 40.773 \\
 &  &  & PLbSB & 12.9432 & 0.018696 & 24.103 \\
\bottomrule
\end{tabular*}
\endgroup
\end{table}

\subsection{Single-pass workflow configuration and component results}

The single-pass workflow uses one production solve per component, with matched initial positions and momenta from
$\mathcal U(-0.01,0.01)$. bSB selects its integration step using the trials shown in
Figure~5(b) of the main text. PLbSB uses the endogenous rules in
Section~S1. Both solvers use the same genomic-prefix refinement, which accepts
reversals that increase the cut value. On the
largest component, prefix refinement removes all four disagreement runs in the PLbSB output.
For bSB, the number of runs falls from 29 to 24 even as the number
of mismatched sites rises from 6698 to 7399.

\begin{table}[!htb]
\centering
\caption{Component-level phasing accuracy and runtime in the single-pass SNP-based
QHap-fast workflow. For each initial connected component on HG002
chromosome~22, $N$ counts vertices and $|\mathcal E|$ counts nonzero
undirected edges. Each arrow runs from the error rate before genomic-prefix refinement
to the rate after refinement. HE and SE use the component
denominators $N$ and $N-1$, respectively. $T_{\mathrm{solve}}$ covers
the production solve and its preliminary work (step-size trials for
bSB or parameter calculation for PLbSB). $T_{\mathrm{refine}}$ measures
genomic-prefix refinement. Times are averaged over two executions of each method.}
\label{tab:haplotype_components}
\begingroup
\fontsize{9pt}{11pt}\selectfont
\renewcommand{\arraystretch}{1}
\setlength{\tabcolsep}{4pt}
\begin{tabular*}{\linewidth}{@{\extracolsep{\fill}}rrrlrrrr@{}}
\toprule
Component & $N$ & $|\mathcal E|$ & Solver & HE (\%) & SE (\%) & $T_{\mathrm{solve}}$ (s) & $T_{\mathrm{refine}}$ (s) \\
\midrule
1 & 278 & 14,726 & bSB & $0\to 0$ & $0\to 0$ & 0.252 & 0.002 \\
 &  &  & PLbSB & $0\to 0$ & $0\to 0$ & 0.220 & 0.003 \\
\addlinespace[2pt]
2 & 420 & 67,410 & bSB & $0\to 0$ & $0\to 0$ & 0.151 & 0.006 \\
 &  &  & PLbSB & $0\to 0$ & $0\to 0$ & 0.110 & 0.006 \\
\addlinespace[2pt]
3 & 1,522 & 181,420 & bSB & $0\to 0$ & $0\to 0$ & 1.857 & 0.015 \\
 &  &  & PLbSB & $0\to 0$ & $0\to 0$ & 1.657 & 0.017 \\
\addlinespace[2pt]
4 & 2,123 & 239,980 & bSB & $41.6863\to 0$ & $0.047125\to 0$ & 0.728 & 0.027 \\
 &  &  & PLbSB & $6.6415\to 0$ & $0.047125\to 0$ & 0.501 & 0.025 \\
\addlinespace[2pt]
5 & 389 & 39,381 & bSB & $0\to 0$ & $0\to 0$ & 0.094 & 0.003 \\
 &  &  & PLbSB & $0\to 0$ & $0\to 0$ & 0.051 & 0.003 \\
\addlinespace[2pt]
6 & 3,265 & 410,192 & bSB & $34.9464\to 0$ & $0.122549\to 0$ & 1.275 & 0.080 \\
 &  &  & PLbSB & $0\to 0$ & $0\to 0$ & 0.872 & 0.046 \\
\addlinespace[2pt]
7 & 4,612 & 488,971 & bSB & $39.1587\to 10.1691$ & $0.195185\to 0.086749$ & 1.558 & 0.101 \\
 &  &  & PLbSB & $29.6184\to 0$ & $0.043375\to 0$ & 1.026 & 0.063 \\
\addlinespace[2pt]
8 & 16,047 & 1,821,966 & bSB & $41.7399\to 46.1083$ & $0.180730\to 0.149570$ & 10.608 & 0.479 \\
 &  &  & PLbSB & $26.8399\to 0$ & $0.024928\to 0$ & 7.275 & 0.460 \\
\bottomrule
\end{tabular*}
\endgroup
\end{table}
\FloatBarrier

\bibliography{sample}